\documentclass[preprint,times,12pt]{elsarticle}

\usepackage{amsmath,amssymb,amsfonts,bm}
\usepackage{amsthm}
\theoremstyle{plain}
\newtheorem{theorem}{Theorem}[section]

\usepackage{tikz}
\usetikzlibrary{arrows.meta,positioning,calc}
\usepackage{booktabs}
\usepackage{longtable}
\usepackage{array}
\usetikzlibrary{arrows.meta,positioning,shapes.geometric}
\usepackage{caption}
\usepackage{graphicx}
\usepackage{float}
\usepackage{booktabs}
\usepackage[a4paper,margin=2.5cm]{geometry}
\usepackage{pdfpages}
\usepackage{amsmath, amssymb, amsthm}
\usepackage[ruled,vlined]{algorithm2e}
\theoremstyle{definition}

\begin{document}

\begin{frontmatter}



\title{Multiband Signal Reconstruction under Flexible MIMO Sampling with Error and Stability Analysis} 


\author[1]{Chenye Lin}
\author[2]{Dong Cheng\corref{cor1}}

\address[1]{School of Mathematical Sciences, Beijing Normal University, Beijing 100875, China}
\address[2]{Department of Mathematics, Faculty of Arts and Sciences, Beijing Normal University, Zhuhai 519087, China}

\cortext[cor1]{Corresponding author}
\ead{chengdong720@163.com}
\begin{abstract}
This paper presents a unified framework for periodically nonuniform multiple-input multiple-output (MIMO) sampling and reconstruction of multiband input signals in the fractional Fourier transform (FrFT) domain. We derive a closed-form reconstruction formula that recovers the input FrFT spectra directly from discrete time FrFT (DTFrFT) measurements. By exploiting the relationship between the DTFrFT and the FrFT, together with the convolution property, we derive a relaxed sampling condition for perfect reconstruction. The condition depends on the total number of periodic sampling sequences across all output channels, whereas the existing FrFT domain MIMO sampling method considered for comparison requires each channel to satisfy an independent sampling constraint. This relaxed condition can reduce the required overall sampling rate and allow more flexible sampling allocation in typical MIMO configurations. Moreover, the proposed method unifies existing frequency domain reconstruction theory across signal types (single-band and multiband), sampling patterns (uniform and nonuniform), and transform domains (Fourier and fractional Fourier). We also establish an upper bound on the reconstruction error under spectrum mismodeling when the inputs are bandlimited to the smallest interval containing the assumed spectral support. Finally, we obtain a stability bound for the proposed reconstruction under perturbed measurements, showing that the reconstruction error is controlled by the minimum singular value of the effective aliasing matrix. Numerical results validate the theoretical analysis.
\end{abstract}


\begin{keyword}


FrFT; nonuniform MIMO sampling; multiband signals; lower overall sampling rates; bandwidth uncertainty; perturbed measurements.
\end{keyword}

\end{frontmatter}

\section{Introduction}
\label{Introduction}

The fractional Fourier transform (FrFT) provides a natural framework for analyzing signals with energy concentrated along chirp-like structures in the time-frequency plane. It can be interpreted as a rotation in this plane~\cite{Namias1980FrFT,Almeida1994FrFT,Ozaktas1996DigitalFrFT,Sejdic2011FrFTSurvey}. This property makes the FrFT particularly suitable for representing nonstationary and wideband signals encountered in applications such as radar, wireless communications, and optical systems. Motivated by these applications, considerable efforts have been devoted to developing sampling theories and reconstruction schemes directly in the FrFT domain, including periodically structured sampling, generalized sampling expansions, and shift-invariant sampling spaces~\cite{Sharma2005PeriodicFrFT,Tao2008FrFTSampling,Wei2010GSEFrFT,Bhandari2012ShiftInvariantFrFT,Shi2014SamplingFrFT,Wei2016GSEMultiFrFT,Zhang2017FrFTSurvey,Wang2018PeriodicLCT,Xu2018OLCTNonuniform,Huo2020RandomLCT,Zhao2018GeneralizedSamplingFrFT}. Meanwhile, practical implementation issues have been investigated through digital and discrete FrFT formulations~\cite{Ozaktas1996DigitalFrFT,Candan2000DFRFT}, and other studies have further extended FrFT sampling theory to nonuniform sampling and function space frameworks~\cite{Zhang2014IrregularFrFT,Liu2015FrFTFunctionSpace,Xu2016RandomizedFrFT,Wang2018FracWavelet}. These developments establish fundamental tools for sampling and reconstructing FrFT domain signals and provide a basis for studying more challenging sub-Nyquist acquisition problems.

A central challenge in sub-Nyquist acquisition is the reconstruction of \emph{multiband} signals. Such signals occupy only a few disjoint spectral bands within a much larger overall bandwidth. This signal structure is particularly relevant to wideband systems, where spectral sparsity can be exploited to reduce sampling requirements. In the conventional Fourier domain, perfect reconstruction conditions and aliasing error behavior under nonuniform sub-Nyquist sampling have been extensively studied~\cite{Venkataramani2000MultibandError}. However, extending these results to multiband signals in the FrFT domain requires further analysis. The resulting aliasing structure depends on the sampling pattern and the fractional order, as well as the geometry of the signal spectrum in the FrFT domain. Recent works have developed spectrum analysis methods for bandlimited and multiband signals under nonuniform sampling in the FrFT domain. These methods determine the alias sets and derive the corresponding spectrum reconstruction formulas~\cite{Ma2022SpectrumMultiband,Ma2024SpectrumNonuniform}.

While single-channel sampling provides the foundation for FrFT domain acquisition, practical sensing and communication systems often involve multiple input signals and multiple receiving channels. In such multiple-input multiple-output (MIMO) systems, including MIMO radar, wideband communication receivers, and array sensing systems, each output generally contains contributions from multiple inputs through different channel responses. Therefore, reconstruction must account for both spectral aliasing caused by sampling and the different linear combinations of input spectra in the MIMO output channels. Recently, a nonuniform MIMO sampling and reconstruction framework for FrFT domain multiband signals was developed in~\cite{Ma2023MIMONonuniform}, with multirate extensions studied in~\cite{Ma2025SIMOMIMOMultirate}. These works establish reconstruction conditions and provide constructive reconstruction procedures, demonstrating the feasibility of multichannel FrFT domain sampling.

In the conventional Fourier domain, Venkataramani and Bresler~\cite{Venkataramani2003MIMOSampling} studied uniform and periodically nonuniform MIMO sampling of multiband signals, allowing different sampling rates across output channels. In the FrFT domain, existing MIMO sampling methods generally impose a minimum sampling rate requirement on each individual sampling channel, even when the sampling rates are allowed to differ across channels. Such requirements may be restrictive in practical systems, where the sampling capability of each channel is often limited by hardware constraints, power consumption, and implementation cost~\cite{Mishali2010MWC,Stoica2007MIMORadar}. As a result, different receiving channels may naturally have heterogeneous sampling capabilities. For example, some channels may support higher sampling rates due to better hardware resources, whereas others may operate under stricter sampling constraints. Under a fixed total sampling budget, requiring each channel to meet a prescribed minimum sampling rate may prevent efficient utilization of available resources and may impose unnecessary requirements on resource-limited channels. Therefore, a practical and important question is whether perfect reconstruction can still be achieved when some output channels are sampled below the minimum rates required by existing methods, provided that additional samples are taken on other channels.

To address this problem, this paper develops a unified framework for periodically nonuniform MIMO sampling and reconstruction in the FrFT domain with flexible sampling allocation. Based on the proposed framework, we derive a closed-form frequency domain reconstruction formula that directly recovers the stacked input FrFT spectra from discrete-time FrFT (DTFrFT) measurements. Unlike the method in~\cite{Ma2023MIMONonuniform}, the proposed method imposes a lower bound on the total sampling rate across all output channels without requiring each individual channel to satisfy a prescribed minimum sampling rate. Consequently, sampling resources can be flexibly redistributed among channels, allowing channels with greater sampling capabilities to compensate for those with limited resources while maintaining exact reconstruction. Moreover, the proposed framework can achieve perfect reconstruction at a lower total sampling rate than that required by the method in~\cite{Ma2023MIMONonuniform}, thereby improving overall sampling efficiency. These advantages provide a more practical solution for multichannel acquisition systems with hardware constraints.

Beyond perfect reconstruction under ideal conditions, we also investigate the effects of spectrum mismodeling and measurement perturbations on reconstruction performance. First, we analyze the reconstruction error when the spectral support of the inputs is underestimated during reconstruction. An upper bound is derived to quantify the impact of out-of-band energy and the conditioning of the reconstruction mapping. Second, we investigate reconstruction stability under perturbed DTFrFT measurements. In particular, different sampling configurations that guarantee perfect reconstruction at the same total sampling rate may exhibit different sensitivities to measurement perturbations. A stability-aware sampling criterion is therefore developed to improve reconstruction robustness, and numerical results verify its effectiveness. The main contributions of this paper are summarized as follows.

\begin{itemize}

\item We derive a closed-form reconstruction formula and a relaxed sampling condition for perfect reconstruction of multiband signals in the FrFT domain under periodically nonuniform MIMO sampling. The proposed framework allows flexible sampling allocation among output channels and can reduce the total sampling rate required for perfect reconstruction. Moreover, it unifies existing frequency domain reconstruction theory across signal types (single-band and multiband), sampling patterns (uniform and nonuniform), and transform domains (Fourier and fractional Fourier).

\item We derive a reconstruction error bound to quantify the effect of underestimating the spectral support of the input signals during reconstruction.

\item We establish a reconstruction stability bound under perturbed DTFrFT measurements and develop a stability-aware sampling design criterion to improve reconstruction robustness.

\end{itemize}

The remainder of this paper is organized as follows. Section~\ref{Preliminaries} introduces the preliminaries. Section~\ref{Unified_Nonuniform_MIMO_FrFT_Sampling_Model} presents the multiband FrFT signal model, the nonuniform MIMO sampling architecture, and the proposed frequency domain reconstruction method. Section~\ref{Reconstruction_Error_under_Bandwidth_Uncertainty} studies reconstruction errors caused by spectrum mismodeling. Section~\ref{stability} derives a reconstruction stability bound under perturbed DTFrFT measurements and develops a stability-aware sampling design criterion. Section~\ref{Numerical_Examples} presents numerical experiments, and Section~\ref{Conclusion} concludes the paper.

\textit{Notations: }The main notations used throughout the paper are summarized in Table~\ref{notation}.

\begingroup
\small
\renewcommand{\arraystretch}{1.12}
\setlength{\tabcolsep}{6pt}
\setlength{\LTleft}{0pt}
\setlength{\LTright}{0pt}

\begin{longtable}{
    @{}
    >{\raggedright\arraybackslash}p{0.18\linewidth}
    >{\raggedright\arraybackslash}p{
        \dimexpr0.82\linewidth-2\tabcolsep\relax}
    @{}
}

\caption{Main notations}
\label{notation}\\

\toprule
\textbf{Symbol} & \textbf{Description} \\
\midrule
\endfirsthead

\toprule
\textbf{Symbol} & \textbf{Description} \\
\midrule
\endhead

\bottomrule
\endfoot

\bottomrule
\endlastfoot

$P,Q$
& Numbers of input and output signals, respectively. \\

$\alpha$
& Fractional order. \\

$s_p(t),z_q(t)$
& $p$-th input signal and $q$-th output signal, respectively. \\

$\boldsymbol{s}(t),\boldsymbol{z}(t)$
& Input and output signal vectors, respectively. \\

$S_{\alpha,p}(u),Z_{\alpha,q}(u)$
& $\alpha$-th order FrFTs of $s_p(t)$ and $z_q(t)$, respectively. \\

$\boldsymbol{S}_{\alpha}(u),\boldsymbol{Z}_{\alpha}(u)$
& FrFT spectra vectors of the input and output signals, respectively. \\

$\boldsymbol{h}(t)$
& MIMO channel. \\

$H_{q,p}(\xi)$
& Standard FT of $h_{q,p}(t)$. \\

$\boldsymbol{H}(\xi)$
& Matrix $[H_{q,p}(\xi)]_{1\leq q\leq Q,\,1\leq p\leq P}$. \\

\addlinespace[4pt]

$\mathcal{J}$
& Assumed multiband spectral support of the input signals. \\

$N_{\mathcal{J}}$
& Number of disjoint spectral bands in $\mathcal{J}$. \\

$\eta_{\ell}^{\mathrm L},\eta_{\ell}^{\mathrm R}$
& Left and right endpoints of the $\ell$-th interval in $\mathcal{J}$. \\

\addlinespace[4pt]

$T_0$
& Base sampling period. \\

$J$
& Length of the sampling pattern. \\

$L_q$
& Number of periodic sampling sequences in channel $q$. \\

$d_{q,\kappa}$
& Sampling offset of the $\kappa$-th sequence in channel $q$,
$d_{q,\kappa}\in\{0,\ldots,J-1\}$. \\

$t_{q,\kappa,n}$
& Sampling time $(d_{q,\kappa}+nJ)T_0$,
where $n\in\mathbb{Z}$ and $\kappa=1,\ldots,L_q$. \\

$z_{q,\kappa}[n]$
& Sample sequence $z_q(t_{q,\kappa,n})$. \\

$Z^{\mathrm d}_{\alpha,q,\kappa}(u)$
& $\alpha$-th order DTFrFT of $z_{q,\kappa}[n]$. \\

$\Gamma_\alpha$
& Fractional frequency spacing $2\pi\sin(\alpha)/T_0$. \\

\addlinespace[4pt]

$N$
& Number of subintervals in the partition of $[0,\Gamma_\alpha/J)$. \\

$[\xi_n,\xi_{n+1})$
& $n$-th subinterval of the partition of $[0,\Gamma_\alpha/J)$. \\

$\Lambda_n$
& Alias index set associated with $[\xi_n,\xi_{n+1})$. \\

$|\Lambda_n|,\Lambda_n(k)$
& Cardinality of $\Lambda_n$ and its $k$-th element, respectively. \\

\addlinespace[4pt]

$\boldsymbol{Z}^{\mathrm d}_{\alpha,q}(u)$
& Vector of DTFrFT components in channel $q$. \\

$\boldsymbol{Z}^{\mathrm d}_{\alpha}(u)$
& Stacked DTFrFT vector of all output channels. \\

$\boldsymbol{S}^{(n)}_{\alpha,p}(u)$
& Vector of shifted input spectra of $s_p(t)$ on the $n$-th subinterval. \\

$\boldsymbol{S}^{(n)}_{\alpha}(u)$
& Stacked vector of shifted input spectra on the $n$-th subinterval. \\

$\boldsymbol{\mathcal{G}}_n(u)$
& Effective MIMO aliasing matrix on $[\xi_n,\xi_{n+1})$. \\

$\boldsymbol{\mathcal{L}}_n(u)$
& Left inverse of $\boldsymbol{\mathcal{G}}_n(u)$. \\

$\widehat{\boldsymbol{S}}^{(n)}_{\alpha}(u)$
& Reconstructed stacked input spectra on the $n$-th subinterval. \\

$R_{\mathrm{samp}}$
& Overall sampling rate of the periodically nonuniform MIMO system. \\

\addlinespace[4pt]

$\mathcal{I}$
& Smallest interval containing the assumed multiband support $\mathcal{J}$. \\

$\boldsymbol{S}^{(n),\mathrm{in}}_{\alpha}(u)$
& Stacked vector of shifted in-band input spectra. \\

$\boldsymbol{S}^{(n),\mathrm{out}}_{\alpha}(u)$
& Stacked vector of shifted out-of-band input spectra. \\

$\Lambda_n^c$
& Alias index set associated with $\mathcal{I}\setminus\mathcal{J}$
on the $n$-th subinterval. \\

$\boldsymbol{\mathcal{G}}_n^c(u)$
& Aliasing matrix associated with the out-of-band input spectra. \\

$\widehat{s}_p(t)$
& Reconstructed $p$-th input signal. \\

$e_p(t)$
& Reconstruction error $s_p(t)-\widehat{s}_p(t)$. \\

$E_{\alpha,p}(u)$
& $\alpha$-th order FrFT of $e_p(t)$. \\

$\boldsymbol{E}_\alpha(u)$
& Vector of FrFT domain reconstruction errors. \\

$\Omega$
& Constant in the reconstruction error bound under spectrum mismodeling. \\

\addlinespace[4pt]

$\boldsymbol{\delta}_n(u)$
& DTFrFT measurement perturbation vector on $[\xi_n,\xi_{n+1})$. \\

$\widetilde{\boldsymbol{Z}}^{\mathrm d}_{\alpha}(u)$
& Perturbed DTFrFT measurement vector. \\

$\widetilde{\boldsymbol{S}}^{(n)}_\alpha(u)$
& Reconstructed stacked input spectra obtained from perturbed measurements. \\

$\widetilde{s}_p(t)$
& Reconstructed $p$-th input signal obtained from perturbed measurements. \\

$\gamma_{\mathrm{stab}}$
& Minimum singular value margin of the effective MIMO aliasing matrices. \\

\addlinespace[4pt]

$\mathcal{P}$
& Sampling configuration $\{L_q,d_{q,\kappa}\}_{q=1,\kappa=1}^{Q,L_q}$. \\

$\mathcal{P}_{\mathrm{feas}}$
& Set of all sampling configurations satisfying the perfect reconstruction condition. \\

$\gamma_{\mathrm{stab}}(\mathcal{P})$
& Stability margin corresponding to sampling configuration $\mathcal{P}$. \\

$\mathcal{P}^{\star}$
& Optimal sampling configuration under the stability-aware design criterion. \\

\end{longtable}
\endgroup

\section{Preliminaries}
\label{Preliminaries}

The $\alpha$-th order fractional Fourier transform (FrFT) of a continuous time signal $s(t)$ is defined as \cite{Namias1980FrFT,Almeida1994FrFT}
\begin{equation*}
S_\alpha(u)
=\mathcal{F}^{\alpha}[s](u)
\triangleq
\int_{-\infty}^{+\infty}
s(t)K_\alpha(t,u)\,\mathrm{d}t,
\end{equation*}
where the kernel is
\begin{equation*}
K_\alpha(t,u)\triangleq
\begin{cases}
A_\alpha
\exp\!\left(
j\frac{\cot(\alpha)}{2}t^2
-jut\csc(\alpha)
+j\frac{\cot(\alpha)}{2}u^2
\right),
& \alpha\neq n\pi,\\
\delta(t-u),
& \alpha=2n\pi,\\
\delta(t+u),
& \alpha=(2n\pm1)\pi,
\end{cases}
\end{equation*}
with
$A_\alpha=\sqrt{\frac{1-j\cot(\alpha)}{2\pi}}$, $n\in\mathbb{Z}$, and $\delta(\cdot)$ denoting the Dirac delta function.

By the periodicity of the FrFT and the symmetry $K_{\alpha+\pi}(t,u)=K_\alpha(t,-u)$, the case $\sin(\alpha)<0$ can be reduced to the case $\sin(\alpha)>0$ by replacing $u$ with $-u$. Without loss of generality, we assume $\alpha\in(0,\pi)$ in the following analysis. In particular, when $\alpha=\pi/2$, the FrFT reduces to the standard Fourier transform (FT), which is defined by
\begin{equation*}
S(\xi)
=\mathcal{F}[s](\xi)
\triangleq
\frac{1}{\sqrt{2\pi}}
\int_{-\infty}^{+\infty}
s(t)e^{-j\xi t}\,\mathrm{d}t.
\end{equation*}

The inverse FrFT of $S_\alpha(u)$ is given by
\begin{equation*}
s(t)
=\mathcal{F}^{-\alpha}[S_\alpha](t)
=\int_{-\infty}^{+\infty}
S_\alpha(u)K_{-\alpha}(u,t)\,\mathrm{d}u.
\end{equation*}
Moreover, the FrFT is a unitary operator on $L^2(\mathbb{R})$ and satisfies Parseval's identity
\begin{equation*}
\int_{-\infty}^{+\infty}|s(t)|^2\,\mathrm{d}t
=
\int_{-\infty}^{+\infty}|S_\alpha(u)|^2\,\mathrm{d}u.
\end{equation*}

The class of continuous multiband signals whose $\alpha$-th order FrFT spectra are supported on a finite union of disjoint bounded intervals $\mathcal{J}$ is denoted by $\mathcal{B}_\alpha(\mathcal{J})$ and defined as
\begin{equation*}
\mathcal{B}_\alpha(\mathcal{J})
=
\left\{
s\in L^2(\mathbb{R})\cap C(\mathbb{R}):
S_\alpha(u)=0, u\notin\mathcal{J}
\right\},
\end{equation*}
where
\begin{equation}
\mathcal{J}
=
\bigcup_{\ell=1}^{N_{\mathcal{J}}}
[\eta_\ell^{\mathrm L},\eta_\ell^{\mathrm R}),
\label{spectra_support}
\end{equation}
with
\begin{equation*}
0
\le
\eta_1^{\mathrm L}
<
\eta_1^{\mathrm R}
<
\eta_2^{\mathrm L}
<
\eta_2^{\mathrm R}
<
\cdots
<
\eta_{N_{\mathcal{J}}}^{\mathrm R}.
\end{equation*}
Here, $N_{\mathcal{J}}$ denotes the number of disjoint spectral bands.

For $\alpha\notin\pi\mathbb{Z}$, the FrFT convolution of $h(t)$ and $s(t)$ is denoted by $z(t)=h(t)\ast_\alpha s(t)$ and defined as
\begin{equation*}
z(t)=
e^{-j\frac{\cot(\alpha)}{2}t^2}
\int_{-\infty}^{+\infty}
h(t-\tau)s(\tau)
e^{j\frac{\cot(\alpha)}{2}\tau^2}
\,\mathrm{d}\tau.
\end{equation*}
It follows from \cite{Shi2010MultichannelFrFT} that
\begin{equation*}
Z_\alpha(u)=
\sqrt{2\pi}\,H(u\csc(\alpha))S_\alpha(u),
\end{equation*}
where $S_\alpha(u)$ and $Z_\alpha(u)$ denote the $\alpha$-th order FrFTs of $s(t)$ and $z(t)$, respectively. Here $H(\xi)$ denotes the standard FT of $h(t)$. 

Let $T>0$ be the sampling period and $d_i\in\mathbb{R}$ be a sampling offset. A continuous time signal $z(t)$ is sampled at $t_{i,n}=(n+d_i)T$, where $n\in\mathbb{Z}$. The samples are $z_i[n]=z(t_{i,n})$. The $\alpha$-th order discrete time FrFT (DTFrFT) of $z_i[n]$ is defined as \cite{Tao2008FrFTSampling}
\begin{equation*}
Z^{\mathrm d}_{\alpha,i}(u)
\triangleq
\sum_{n=-\infty}^{+\infty}
z_i[n]K_\alpha(t_{i,n},u).
\end{equation*}

\section{Unified Nonuniform MIMO FrFT Sampling Model}
\label{Unified_Nonuniform_MIMO_FrFT_Sampling_Model}

\begin{figure}[t]
  \centering
  \begin{tikzpicture}[
      xshift=-4cm,   
      >=Latex,
      every node/.style={font=\small},
      block/.style={
        draw,
        rounded corners,
        thick,
        align=center,
        inner sep=4pt,
        minimum width=2.9cm,
        minimum height=1.3cm
      },
      tblock/.style={block, fill=blue!5},
      fblock/.style={block, fill=green!8},
      samp/.style={
        diamond,
        draw,
        thick,
        fill=orange!15,
        aspect=2,
        inner sep=1.2pt
      },
      arr/.style={->, line width=0.9pt}
    ]

    \node at (-4, 0.9) {$s_1(t)$};
    \node at (-4, 0.0) {$\vdots$};
    \node at (-4,-0.9) {$s_P(t)$};

    \node[tblock] (H) at (-1.6,0) {MIMO\\channel $\boldsymbol{h}(t)$};

    \draw[arr] (-3.4, 0.9) -- (H.110);
    \draw[arr] (-3.4,-0.9) -- (H.250);

    \node at (0.4, 0.9) {$z_1(t)$};
    \node at (0.4, 0.0) {$\vdots$};
    \node at (0.4,-0.9) {$z_Q(t)$};

    \draw[arr] (H.70)  -- (-0.2, 0.9);
    \draw[arr] (H.290) -- (-0.2,-0.9);

    \node[samp] (ADtop) at (2.0, 0.9) {};
    \node[samp] (ADbot) at (2.0,-0.9) {};
    \node at (2.0, 0.0) {$\vdots$};

    \draw[arr] (0.9, 0.9) -- (ADtop.west);
    \draw[arr] (0.9,-0.9) -- (ADbot.west);

    \node[font=\scriptsize] at (2.0,  1.55) {A/D};
    \node[font=\scriptsize] at (2.0, -1.55) {A/D};

    \node[font=\scriptsize] at (3.1,  1.1) {$z_{1,\kappa}[n]$};
    \node[font=\scriptsize] at (3.1, -1.1) {$z_{Q,\kappa}[n]$};

    \node[fblock] (DT) at (4.1,0) {DTFrFT};

    \draw[arr] (ADtop.east) -- (DT.110);
    \draw[arr] (ADbot.east) -- (DT.250);

    \node at (5.8, 0.9) {$Z^d_{\alpha,1}(u)$};
    \node at (5.8, 0.0) {$\vdots$};
    \node at (5.8,-0.9) {$Z^d_{\alpha,Q}(u)$};

    \draw[arr] (DT.70)  -- (5.2, 0.9);
    \draw[arr] (DT.290) -- (5.2,-0.9);

    \node[fblock] (Rec) at (8.0,0) {FrFT recon};

    \draw[arr] (6.3, 0.9) -- (Rec.110);
    \draw[arr] (6.3,-0.9) -- (Rec.250);

    \node at (10.3, 0.9) {$\widehat{S}_{\alpha,1}(u)$};
    \node at (10.3, 0.0) {$\vdots$};
    \node at (10.3,-0.9) {$\widehat{S}_{\alpha,P}(u)$};

    \draw[arr] (Rec.70)  -- (9.7, 0.9);
    \draw[arr] (Rec.290) -- (9.7,-0.9);

  \end{tikzpicture}
  \caption{MIMO sampling and FrFT domain reconstruction.}
  \label{mimo-time-frft}
\end{figure}
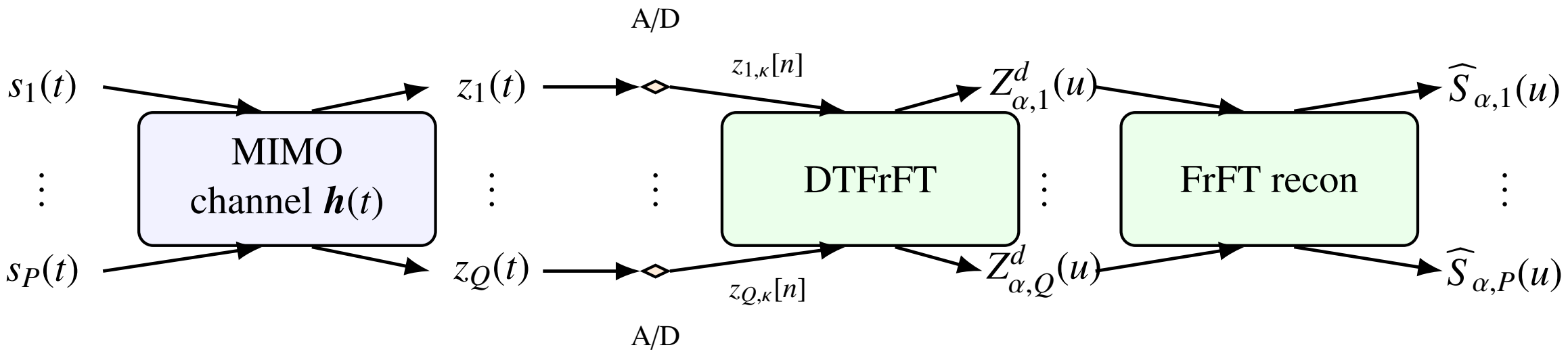

In this section, we build on the framework in~\cite{Ma2023MIMONonuniform} to develop a frequency domain description of periodically nonuniform MIMO sampling of multiband signals in the FrFT domain. We then derive a corresponding frequency domain reconstruction formula for such multiband signals. The complete sampling and reconstruction pipeline is depicted in Figure~\ref{mimo-time-frft}.

\subsection{MIMO input–output relation in the FrFT domain}

Consider a MIMO system with $P$ continuous multiband input signals and $Q$ output signals. Assume that the spectra of all input signals are supported on the set $\mathcal{J}$ defined in~\eqref{spectra_support}. We denote the input and output vectors by
\begin{equation*}
\boldsymbol{s}(t)
=
\big[s_1(t),\dots,s_P(t)\big]^{\mathsf T},\qquad
\boldsymbol{z}(t)
=
\big[z_1(t),\dots,z_Q(t)\big]^{\mathsf T},
\end{equation*}
and the MIMO channel by the $Q\times P$ matrix
\begin{equation*}
\boldsymbol{h}(t)
=
\big[h_{q,p}(t)\big]_{1\le q\le Q,\,1\le p\le P}. 
\end{equation*}
Then the MIMO system can be expressed as
\begin{equation*}
\boldsymbol{z}(t)
=
\boldsymbol{h}(t)*_\alpha \boldsymbol{s}(t).
\end{equation*}
For a fixed fractional order $\alpha$, we denote the $\alpha$-th order FrFTs  of $s_p(t)$ and $z_q(t)$ by $S_{\alpha,p}(u)$ and $Z_{\alpha,q}(u)$, respectively, and collect them into the vectors
\begin{equation*}
\boldsymbol{S}_{\alpha}(u)
=
\big[S_{\alpha,1}(u),\dots,S_{\alpha,P}(u)\big]^{\mathsf T},\qquad
\boldsymbol{Z}_{\alpha}(u)
=
\big[Z_{\alpha,1}(u),\dots,Z_{\alpha,Q}(u)\big]^{\mathsf T}. 
\end{equation*}
Let $H_{q,p}(\xi)$ be the standard FT of $h_{q,p}(t)$ and define
\begin{equation*}
\boldsymbol{H}(\xi)
=
\big[H_{q,p}(\xi)\big]_{1\le q\le Q,\,1\le p\le P}.
\end{equation*}
Using the convolution property of the FrFT, we can write the MIMO input--output relation in the FrFT domain as
\begin{equation}
\boldsymbol{Z}_{\alpha}(u)
=
\sqrt{2\pi}\,\boldsymbol{H}(u\csc(\alpha))\,\boldsymbol{S}_{\alpha}(u),
\qquad u\in\mathbb{R}.
\label{MIMO_FrFT_relation}
\end{equation}
It follows from~\eqref{MIMO_FrFT_relation} that the output spectra are also supported on $\mathcal{J}$, i.e.,
\begin{equation*}
Z_{\alpha,q}(u)=0,\quad u\notin\mathcal{J},\qquad q=1,\dots,Q.
\end{equation*}

\subsection{Periodically nonuniform sampling at the outputs}

\begin{figure}[t]
    \centering
    \includegraphics[
        width=0.95\linewidth,
        height=0.25\textheight,
        keepaspectratio
    ]{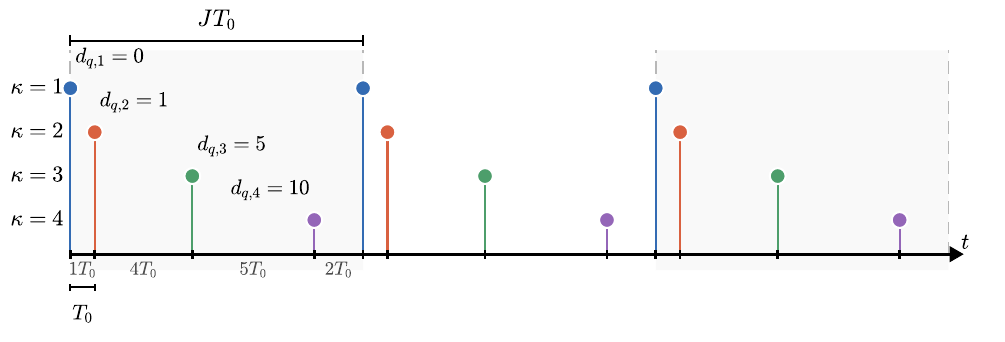}
   \caption{Illustration of periodic nonuniform sampling with $J=12$ and  $[d_{q,1},d_{q,2},d_{q,3},d_{q,4}]=[0,1,5,10]$.}
    \label{periodic_nonuniform_sampling}
\end{figure}

We now describe the nonuniform sampling scheme. For each output channel $q$, $z_q(t)$ is periodically and nonuniformly sampled at $t_{q,\kappa,n}=(d_{q,\kappa}+nJ)T_0$, where $n\in\mathbb{Z}$, $\kappa=1,\dots,L_q$, and $d_{q,\kappa}\in\{0,\dots,J-1\}$. Here, $T_0$ is the base sampling period ($0<T_0\leq\frac{2\pi\sin(\alpha)}{\eta_{N_{\mathcal{J}}}^{\mathrm R}}$) and $J$ is the length of the sampling pattern. The samples are $z_{q,\kappa}[n]=z_q(t_{q,\kappa,n})$. An example is shown in Figure~\ref{periodic_nonuniform_sampling}.

The DTFrFT of $z_{q,\kappa}[n]$ with order $\alpha$ is  denoted by $Z^{\mathrm d}_{\alpha,q,\kappa}(u)$. Let 
\begin{equation*}
\Gamma_{\alpha}
:=
\frac{2\pi\sin(\alpha)}{T_0} 
\end{equation*}
be the fractional frequency spacing. A standard derivation \cite{Ma2022SpectrumMultiband} (essentially a Poisson summation formula for the DTFrFT) shows that
\begin{equation}
\begin{aligned}
Z^{\mathrm d}_{\alpha,q,\kappa}(u)
&=
\frac{1}{J T_0}
\mathrm{e}^{j\cot(\alpha)u^{2}/2}
\sum_{m=0}^{J-1}
Z_{\alpha,q}\!\left(u+\frac{m\Gamma_{\alpha}}{J}\right)
\\
&\quad{}\times
\mathrm{e}^{j\frac{2\pi}{J} m d_{q,\kappa}}
\exp\!\left(
-\frac{j\cot(\alpha)}{2}
\Big(u+\frac{m\Gamma_{\alpha}}{J}\Big)^{2}
\right),
\qquad u\in[0,\Gamma_\alpha/J). 
\end{aligned}
\label{alias_basic}
\end{equation}
Thus the DTFrFT of each sampled sequence is a weighted superposition of $J$ shifted replicas of the continuous time spectrum $Z_{\alpha,q}(u)$.

\subsection{Common alias partition and matrix representation}

Since all output spectra are supported on $\mathcal{J}$, it is convenient to analyze aliasing over a single fundamental interval. We restrict $u$ to $[0,\Gamma_{\alpha}/J)$ and fold the support $\mathcal{J}$ modulo $\Gamma_{\alpha}/J$. The endpoints of the folded intervals are of the form
\begin{equation*}
0,\quad \frac{\Gamma_{\alpha}}{J},
\quad
\mathrm{mod}\!\left(\eta_{\ell}^{\mathrm L},\,\frac{\Gamma_{\alpha}}{J}\right),
\quad
\mathrm{mod}\!\left(\eta_{\ell}^{\mathrm R},\,\frac{\Gamma_{\alpha}}{J}\right),
\qquad \ell=1,\dots,N_{\mathcal{J}},
\end{equation*}
where the operator \(\mathrm{mod}(\cdot, \Gamma_\alpha / J)\) maps its argument to the interval \([0, \Gamma_\alpha / J)\) via modulo reduction (i.e., the remainder after division by \(\Gamma_\alpha / J)\). Sorting all distinct values in increasing order yields a partition
\begin{equation}
\Big[0,\tfrac{\Gamma_{\alpha}}{J}\Big)
=
\bigcup_{n=1}^{N}\big[\xi_n,\xi_{n+1}\big),
\qquad 0=\xi_1<\xi_2<\dots<\xi_{N+1}=\tfrac{\Gamma_{\alpha}}{J},
\label{interval_partition}
\end{equation}

For each subinterval $[\xi_n,\xi_{n+1})$ we define the alias index set
\begin{equation*}
\Lambda_n
:=
\left\{
m\in\{0,\dots,J-1\}:
\big[\xi_n+\tfrac{m\Gamma_{\alpha}}{J},
      \xi_{n+1}+\tfrac{m\Gamma_{\alpha}}{J}\big)
\subset\mathcal{J}
\right\}, 
\end{equation*}
where $|\Lambda_n|$ and $\Lambda_n(k)$ denote the cardinality of $\Lambda_n$ and its $k$-th smallest element, respectively. If $u\in[\xi_n,\xi_{n+1})$ and $m\notin\Lambda_n$, then $Z_{\alpha,q}(u+m\Gamma_{\alpha}/J)=0$ for all $q$, so the corresponding term in \eqref{alias_basic} vanishes. Hence, by \eqref{MIMO_FrFT_relation}, for $u\in[\xi_n,\xi_{n+1})$,
\begin{equation}
\begin{aligned}
Z^{\mathrm d}_{\alpha,q,\kappa}(u)
&=
\frac{\sqrt{2\pi } }{J T_0}
\mathrm{e}^{j\cot(\alpha) u^{2}/2}
\sum_{m\in\Lambda_n}
\sum_{p=1}^{P}
H_{q,p}\!\left((u+\frac{m\Gamma_{\alpha}}{J})\csc(\alpha)\right)
S_{\alpha,p}\!\left(u+\frac{m\Gamma_{\alpha}}{J}\right)
\\
&\quad{}\times
\mathrm{e}^{j\frac{2\pi}{J} m d_{q,\kappa}}
\exp\!\left(
-\frac{j\cot(\alpha)}{2}
\Big(u+\frac{m\Gamma_{\alpha}}{J}\Big)^{2}
\right).
\end{aligned}
\label{alias_subinterval}
\end{equation}

We now stack all DTFrFT components into a single vector
\begin{equation}
\boldsymbol{Z}^{\mathrm d}_{\alpha}(u)
=
\big[
\boldsymbol{Z}^{\mathrm d}_{\alpha,1}(u)^{\mathsf T},
\dots,
\boldsymbol{Z}^{\mathrm d}_{\alpha,Q}(u)^{\mathsf T}
\big]^{\mathsf T}
\in\mathbb{C}^{\sum_{q=1}^{Q}L_q},
\label{DTFrFT_vector}
\end{equation}
where
\begin{equation*}
\boldsymbol{Z}^{\mathrm d}_{\alpha,q}(u)
=
\big[
Z^{\mathrm d}_{\alpha,q,1}(u),
\dots,
Z^{\mathrm d}_{\alpha,q,L_q}(u)
\big]^{\mathsf T}. 
\end{equation*}
Similarly, for a fixed $n$, we collect the shifted input spectra into
\begin{equation}
\boldsymbol{S}^{(n)}_{\alpha}(u)
=
\big[
\boldsymbol{S}^{(n)}_{\alpha,1}(u)^{\mathsf T},
\dots,
\boldsymbol{S}^{(n)}_{\alpha,P}(u)^{\mathsf T}
\big]^{\mathsf T}
\in\mathbb{C}^{P|\Lambda_n|},
\label{shifted_input_spectra_vector}
\end{equation}
with
\begin{equation*}
\boldsymbol{S}^{(n)}_{\alpha,p}(u)
=
\Big[
S_{\alpha,p}\big(u+\Lambda_n(1)\tfrac{\Gamma_{\alpha}}{J}\big),
\dots,
S_{\alpha,p}\big(u+\Lambda_n(|\Lambda_n|)\tfrac{\Gamma_{\alpha}}{J}\big)
\Big]^{\mathsf T}. 
\end{equation*}
 
Equation~\eqref{alias_subinterval} can then be rewritten compactly as
\begin{equation*}
\boldsymbol{Z}^{\mathrm d}_{\alpha}(u)
=\mathrm{e}^{j\cot(\alpha)u^{2}/2}
\boldsymbol{\mathcal{G}}_n(u)\,
\boldsymbol{S}^{(n)}_{\alpha}(u),
\qquad
u\in[\xi_n,\xi_{n+1}),
\end{equation*}
where the matrix $\boldsymbol{\mathcal{G}}_{n}(u)\in\mathbb{C}^{(\sum_{q=1}^{Q}L_q)\times P|\Lambda_n|}$ takes the block form
\begin{equation}
\boldsymbol{\mathcal{G}}_n(u)=
\begin{bmatrix}
\mathbf{g}_{\alpha,1}^{(1,1)}(u) & \cdots & \mathbf{g}_{\alpha,1}^{(1,|\Lambda_n|)}(u) & \cdots &
\mathbf{g}_{\alpha,P}^{(1,1)}(u) & \cdots & \mathbf{g}_{\alpha,P}^{(1,|\Lambda_n|)}(u) \\
\mathbf{g}_{\alpha,1}^{(2,1)}(u) & \cdots & \mathbf{g}_{\alpha,1}^{(2,|\Lambda_n|)}(u) & \cdots &
\mathbf{g}_{\alpha,P}^{(2,1)}(u) & \cdots & \mathbf{g}_{\alpha,P}^{(2,|\Lambda_n|)}(u) \\
\vdots & \ddots & \vdots & \ddots & \vdots & \ddots & \vdots \\
\mathbf{g}_{\alpha,1}^{(Q,1)}(u) & \cdots & \mathbf{g}_{\alpha,1}^{(Q,|\Lambda_n|)}(u) & \cdots &
\mathbf{g}_{\alpha,P}^{(Q,1)}(u) & \cdots & \mathbf{g}_{\alpha,P}^{(Q,|\Lambda_n|)}(u)
\end{bmatrix}.
\label{G_n(u)}
\end{equation}
Here each $\mathbf{g}_{\alpha,p}^{(q,k)}(u)$ is given by
\[
\mathbf{g}_{\alpha,p}^{(q,k)}(u)=
\begin{bmatrix}
\beta_{n,k,q,1}\,
H_{q,p}\!\left(\left(u+\Lambda_n(k)\tfrac{\Gamma_\alpha}{J}\right)\csc(\alpha)\right)
\\[1.5mm]
\beta_{n,k,q,2}\,
H_{q,p}\!\left(\left(u+\Lambda_n(k)\tfrac{\Gamma_\alpha}{J}\right)\csc(\alpha)\right)
\\
\vdots
\\
\beta_{n,k,q,L_q}\,
H_{q,p}\!\left(\left(u+\Lambda_n(k)\tfrac{\Gamma_\alpha}{J}\right)\csc(\alpha)\right)
\end{bmatrix},
\]
where
\[
\beta_{n,k,q,i}
=\frac{\sqrt{2\pi}}{J T_0}\,
e^{j\frac{2\pi}{J}\Lambda_n(k)\, d_{q,i}}\;
e^{-j\frac{\cot(\alpha)}{2}
\left(u+\Lambda_n(k)\tfrac{\Gamma_\alpha}{J}\right)^{2}}.
\]

\subsection{Ideal reconstruction}

Assume first that the multiband model is correct, i.e., that all input spectra are supported on $\mathcal{J}$. Suppose that $\boldsymbol{\mathcal{G}}_n(u)$ has full column rank for every $n=1,\dots,N$ and every $u\in[\xi_n,\xi_{n+1})$. Then there exists a left inverse $\boldsymbol{\mathcal{L}}_n(u)\in\mathbb{C}^{P|\Lambda_n|\times (\sum_{q=1}^{Q}L_q)}$ such that
\begin{equation*}
\boldsymbol{\mathcal{L}}_n(u)\,\boldsymbol{\mathcal{G}}_n(u)=\boldsymbol{I}_{P|\Lambda_n|}.
\end{equation*}
It follows that the input spectra can be recovered from the DTFrFT samples via
\begin{equation}
\widehat{\boldsymbol{S}}^{(n)}_{\alpha}(u)
=\mathrm{e}^{-j\cot(\alpha)u^{2}/2}
\boldsymbol{\mathcal{L}}_n(u)\,
\boldsymbol{Z}^{\mathrm d}_{\alpha}(u),
\qquad u\in[\xi_n,\xi_{n+1}),
\label{reconstruction formula}
\end{equation}
which yields $S_{\alpha,p}(u)$ for all $u\in\mathcal{J}$ by assembling the contributions from the different aliases and subintervals. In practice, one may choose the Moore--Penrose pseudoinverse $\boldsymbol{\mathcal{L}}_n(u)=\big(\boldsymbol{\mathcal{G}}_n(u)^{\mathsf H}\boldsymbol{\mathcal{G}}_n(u)\big)^{-1}\boldsymbol{\mathcal{G}}_n(u)^{\mathsf H}$ as the left inverse. Algorithm~\ref{mimo_frft_reconstruction} summarizes the reconstruction procedure for multiband MIMO signals in the FrFT domain. The following theorem states the corresponding perfect reconstruction condition.

\begin{theorem}
Let $s_p(t)$, $1\le p\le P$, and $z_q(t)$, $1\le q\le Q$, denote the multiband input and output signals of the MIMO system $\boldsymbol{h}(t)$, respectively. Let $\boldsymbol{\mathcal{G}}_{n}(u)$ be defined in~\eqref{G_n(u)}. If $\boldsymbol{\mathcal{G}}_{n}(u)$ has full column rank for every $n=1,\dots,N$ and every $u\in[\xi_n,\xi_{n+1})$, then the input spectra $S_{\alpha,p}(u)$, $1\le p\le P$, can be exactly recovered from the output samples according to
\begin{equation*}
\widehat{\boldsymbol{S}}^{(n)}_{\alpha}(u)
=
\mathrm{e}^{-j\cot(\alpha)u^{2}/2}
\boldsymbol{\mathcal{L}}_n(u)\,
\boldsymbol{Z}^{\mathrm d}_{\alpha}(u),
\qquad
u\in[\xi_n,\xi_{n+1}), 
\end{equation*}
where $\widehat{\boldsymbol{S}}^{(n)}_{\alpha}(u)$ denotes the reconstruction of the vector defined in~\eqref{shifted_input_spectra_vector}, $\boldsymbol{Z}^{\mathrm d}_{\alpha}(u)$ is defined in~\eqref{DTFrFT_vector}, and $\boldsymbol{\mathcal{L}}_n(u)$ is a left inverse of $\boldsymbol{\mathcal{G}}_{n}(u)$.
\end{theorem}

\begin{algorithm}[t]
\caption{Nonuniform MIMO FrFT reconstruction algorithm.}
\label{mimo_frft_reconstruction}

\KwIn{
MIMO channel matrix $\boldsymbol{h}(t)$, fractional order $\alpha$, base sampling period $T_0$, sampling pattern length $J$, assumed spectral support $\mathcal{J}$ of the input signals, sampling offsets $d_{q,\kappa}$, and samples $\{z_{q,\kappa}[n]\}$.
}

\KwOut{
Reconstructed input spectra $\widehat{S}_{\alpha,p}(u)$, $1\le p\le P$.
}

Compute $Z^{\mathrm d}_{\alpha,q,\kappa}(u)$ and $\Gamma_{\alpha}=2\pi\sin(\alpha)/T_0$\;

Partition $\left[0,\Gamma_{\alpha}/J\right)$ into $\{[\xi_n,\xi_{n+1})\}_{n=1}^{N}$ and determine $\{\Lambda_n\}_{n=1}^{N}$\;

\For{$n=1,\ldots,N$}{
Construct $\boldsymbol{\mathcal G}_n(u)$ according to~\eqref{G_n(u)}\;

\If{$\operatorname{rank}\boldsymbol{\mathcal G}_n(u)
=P|\Lambda_n|$}{
Compute a left inverse
$\boldsymbol{\mathcal L}_n(u)$\;

Recover
\[
\widehat{\boldsymbol S}^{(n)}_{\alpha}(u)
=
e^{-j\cot(\alpha)u^2/2}
\boldsymbol{\mathcal L}_n(u)
\boldsymbol Z^{\mathrm d}_{\alpha}(u)
\]
for $u\in[\xi_n,\xi_{n+1})$\;
}
}

Assemble $\widehat{\boldsymbol S}^{(n)}_{\alpha}(u)$ over all subintervals to obtain $\widehat{S}_{\alpha,p}(u)$, $1\le p\le P$\;

\end{algorithm}

\newtheoremstyle{myremark}
  {3pt}{3pt}
  {\normalfont}{}
  {\bfseries}{}
  {1em}
  {\thmname{#1}~\thmnumber{#2}\thmnote{\ \textit{#3}}}

\theoremstyle{myremark}
\newtheorem{remark}{Remark}[section]

\newcommand{\remarklead}[1]{\textit{#1}\quad}

\begin{remark}[Generality of the proposed framework]
\remarklead{The single wideband case is a special case of the multiband model, so the frequency domain reconstruction formula ~\eqref{reconstruction formula} also works for a single band. If $Q/P$ is an integer, we can set $J=Q/P$ and use $L_q=1$ on each output channel. Then the formula becomes the standard uniform sampling VSE reconstruction in the FrFT domain. In particular, when $P=1$, it reduces to the FrFT domain GSE reconstruction as presented in~\cite{Wei2010GSEFrFT}. Setting $\alpha=\pi/2$ in the FrFT domain VSE formula yields the standard Fourier domain VSE reconstruction as described in~\cite{Seidner2000VSE}. When $P=1$, the latter reduces to the Fourier domain GSE as shown in~\cite{Papoulis1977GSE}.  When $Q/P$ is not an integer, we can use nonuniform sampling and still attain the lower bound on the total sampling rate if the corresponding aliasing matrices have full column rank at that rate.  Therefore, this formula allows flexible combinations of signal types (single-band or multiband), sampling types (uniform or nonuniform), and transform domains (Fourier or FrFT), providing a unified yet flexible reconstruction method. The stability analysis in Section~\ref{stability} also applies to the single wideband case.}
\end{remark}

\subsection{Sampling rate comparison}

Since the sampling rate of the $q$-th output channel is $\frac{L_q}{J T_0}$, the overall sampling rate of the periodically nonuniform MIMO system is
\[
R_{\mathrm{samp}}:=\frac{1}{J T_0}\sum_{q=1}^{Q}L_q.
\]
For the frequency domain reconstruction scheme developed in this paper, ideal reconstruction on the $n$th alias set requires that a left inverse $\mathcal{L}_n(u)$ exists for all $u\in[\xi_n,\xi_{n+1})$. Hence, the total number of periodic sampling sequences across all output channels must satisfy
\begin{equation}
\sum_{q=1}^{Q} L_q \;\ge\; P|\Lambda_n|.
\label{ours-rate-condition}
\end{equation}

For comparison, consider the nonuniform MIMO sampling and reconstruction framework in~\cite{Ma2023MIMONonuniform}. When the same assumed spectral support $\mathcal{J}$ is used for all output channels, the sampling rate requirements of~\cite{Ma2023MIMONonuniform} on each subinterval are more restrictive and require
\begin{equation*}
\sum_{q=1}^{Q} L_q \;\ge\; Q|\Lambda_n|, 
\end{equation*}
together with the constraint
\begin{equation}
L_q \;\ge\; |\Lambda_n|, 
\qquad q=1,\ldots,Q .
\label{ma-per-branch-condition}
\end{equation}

This comparison highlights the following two advantages of the proposed reconstruction scheme over the method in \cite{Ma2023MIMONonuniform}:
\begin{itemize}
  \item \emph{Sampling allocation  flexibility.}
  In the scheme of \cite{Ma2023MIMONonuniform}, the requirement
  \eqref{ma-per-branch-condition} prevents oversampling on some channels from compensating for undersampling on  other channels: if
  $L_q < |\Lambda_n|$ for some $q$, then perfect reconstruction cannot be achieved, no matter how large the remaining $\{L_{q'}\}$ are chosen. In the proposed framework, the sampling rate condition in~\eqref{ours-rate-condition} constrains only the total number of periodic sampling sequences $\sum_{q=1}^{Q}L_q$. Thus, oversampling on certain channels can compensate for insufficient sampling on others, provided that the corresponding aliasing matrices have full column rank.

\item \emph{Lower required sampling rate.}
In the common case of MIMO reconstruction where $Q>P$, the lower bound on the required sampling rate is strictly smaller for the proposed method than for the reconstruction framework in~\cite{Ma2023MIMONonuniform}, while still guaranteeing perfect reconstruction of the input spectra.
\end{itemize}

\section{Reconstruction Error under Spectrum Mismodeling}

\label{Reconstruction_Error_under_Bandwidth_Uncertainty}

In many practical MIMO sensing and communication systems, the fractional spectral support of the input signals is not known exactly. In practice, the spectral support of the input signal in the system may extend beyond the assumed bandwidth. Imperfect front-end filtering, channel dispersion, or small errors in carrier and chirp parameters may cause some signal energy to fall outside the assumed multiband region $\mathcal{J}$. Even when the sampling conditions in Section~\ref{Unified_Nonuniform_MIMO_FrFT_Sampling_Model} are satisfied for the chosen multiband model, such out of band energy may introduce reconstruction errors. We next analyse the effect of out of band energy on reconstruction when the actual signal spectrum extends beyond the assumed multiband region $\mathcal{J}$. 

We consider the situation where the true input spectra are supported on $\mathcal{I}$, the smallest interval containing the assumed multiband support $\mathcal{J}$.

For each subinterval $[\xi_n,\xi_{n+1})$, we define the alias index set associated with $\mathcal{I}\setminus\mathcal{J}$ as
\begin{equation*}
\Lambda_n^c
:=
\left\{
m\in\{0,\dots,J-1\}:
\big[\xi_n+\tfrac{m\Gamma_{\alpha}}{J},
      \xi_{n+1}+\tfrac{m\Gamma_{\alpha}}{J}\big)
\subset\mathcal{I}\setminus\mathcal{J}
\right\}, 
\end{equation*}
where $|\Lambda_n^c|$ and $\Lambda_n^c(k)$ denote its cardinality and its $k$-th smallest element respectively. By splitting the sum over $m$ into two sums over $\Lambda_n$ and $\Lambda_n^c$, we can rewrite~\eqref{alias_basic} as
\begin{equation*}
\begin{aligned}
Z^{\mathrm d}_{\alpha,q,\kappa}(u)
&=
\frac{\sqrt{2\pi}}{JT_0}
\mathrm{e}^{j\cot(\alpha)u^2/2}
\left(
\sum_{m\in\Lambda_n}
+
\sum_{m\in\Lambda_n^c}
\right)
\sum_{p=1}^{P}
H_{q,p}\!\left(
\left(u+\frac{m\Gamma_\alpha}{J}\right)\csc(\alpha)
\right)
\\
&\quad{}\times
S_{\alpha,p}\!\left(u+\frac{m\Gamma_\alpha}{J}\right)
\mathrm{e}^{j\frac{2\pi}{J}md_{q,\kappa}}
\exp\!\left(
-\frac{j\cot(\alpha)}{2}
\left(u+\frac{m\Gamma_\alpha}{J}\right)^2
\right).
\end{aligned}
\end{equation*}
Stacking all DTFrFT components as in \eqref{DTFrFT_vector}, we obtain
\begin{equation}
\boldsymbol{Z}^{\mathrm d}_{\alpha}(u)
=
\mathrm{e}^{j\cot(\alpha)u^{2}/2}
\left[
\boldsymbol{\mathcal{G}}_n(u)
\boldsymbol{S}^{(n),\mathrm{in}}_{\alpha}(u)
+
\boldsymbol{\mathcal{G}}^{\mathrm c}_n(u)
\boldsymbol{S}^{(n),\mathrm{out}}_{\alpha}(u)
\right],
\qquad
u\in[\xi_n,\xi_{n+1}),
\label{measurement_model_mismatch}
\end{equation}
where $\boldsymbol{S}^{(n),\mathrm{in}}_{\alpha}(u):=\boldsymbol{S}^{(n)}_{\alpha}(u)$ is given by \eqref{shifted_input_spectra_vector}, and
\begin{equation*}
\boldsymbol{S}^{(n),\mathrm{out}}_{\alpha}(u)
=
\big[
\boldsymbol{S}^{(n),\mathrm{out}}_{\alpha,1}(u)^{\mathsf T},
\dots,
\boldsymbol{S}^{(n),\mathrm{out}}_{\alpha,P}(u)^{\mathsf T}
\big]^{\mathsf T}
\in\mathbb{C}^{P|\Lambda_n^c|},
\end{equation*}
with
\begin{equation*}
\boldsymbol{S}^{(n),\mathrm{out}}_{\alpha,p}(u)
=
\Big[
S_{\alpha,p}\big(u+\Lambda_n^c(1)\tfrac{\Gamma_{\alpha}}{J}\big),
\dots,
S_{\alpha,p}\big(u+\Lambda_n^c(|\Lambda_n^c|)\tfrac{\Gamma_{\alpha}}{J}\big)
\Big]^{\mathsf T}.
\end{equation*}
The matrix $\boldsymbol{\mathcal{G}}_n(u)$ is given by \eqref{G_n(u)}, and $\boldsymbol{\mathcal{G}}_n^c(u)$ is obtained by replacing $\Lambda_n$ with $\Lambda_n^c$ throughout the definition of $\boldsymbol{\mathcal{G}}_n(u)$ , i.e., 
\begin{equation*}
\boldsymbol{\mathcal{G}}_n^c(u)=
\begin{bmatrix}
\mathbf{g}_{\alpha,1}^{\mathrm{c},(1,1)}(u) & \cdots &
\mathbf{g}_{\alpha,1}^{\mathrm{c},(1,|\Lambda_n^c|)}(u) & \cdots &
\mathbf{g}_{\alpha,P}^{\mathrm{c},(1,1)}(u) & \cdots &
\mathbf{g}_{\alpha,P}^{\mathrm{c},(1,|\Lambda_n^c|)}(u) \\
\mathbf{g}_{\alpha,1}^{\mathrm{c},(2,1)}(u) & \cdots &
\mathbf{g}_{\alpha,1}^{\mathrm{c},(2,|\Lambda_n^c|)}(u) & \cdots &
\mathbf{g}_{\alpha,P}^{\mathrm{c},(2,1)}(u) & \cdots &
\mathbf{g}_{\alpha,P}^{\mathrm{c},(2,|\Lambda_n^c|)}(u) \\
\vdots & \ddots & \vdots & \ddots &
\vdots & \ddots & \vdots \\
\mathbf{g}_{\alpha,1}^{\mathrm{c},(Q,1)}(u) & \cdots &
\mathbf{g}_{\alpha,1}^{\mathrm{c},(Q,|\Lambda_n^c|)}(u) & \cdots &
\mathbf{g}_{\alpha,P}^{\mathrm{c},(Q,1)}(u) & \cdots &
\mathbf{g}_{\alpha,P}^{\mathrm{c},(Q,|\Lambda_n^c|)}(u)
\end{bmatrix},
\end{equation*}

\[
\mathbf{g}_{\alpha,p}^{\mathrm{c},(q,k)}(u)=
\begin{bmatrix}
\beta_{n,k,q,1}^{\mathrm{c}}\,
H_{q,p}\!\left(\left(u+\Lambda_n^c(k)\tfrac{\Gamma_\alpha}{J}\right)\csc(\alpha)\right)
\\[1.5mm]
\beta_{n,k,q,2}^{\mathrm{c}}\,
H_{q,p}\!\left(\left(u+\Lambda_n^c(k)\tfrac{\Gamma_\alpha}{J}\right)\csc(\alpha)\right)
\\
\vdots
\\
\beta_{n,k,q,L_q}^{\mathrm{c}}\,
H_{q,p}\!\left(\left(u+\Lambda_n^c(k)\tfrac{\Gamma_\alpha}{J}\right)\csc(\alpha)\right)
\end{bmatrix},
\]

\[
\beta_{n,k,q,i}^{\mathrm{c}}
=\frac{\sqrt{2\pi}}{J T_0}\,
e^{j\frac{2\pi}{J}\Lambda_n^c(k)\,d_{q,i}}\;
e^{-j\frac{\cot(\alpha)}{2}
\left(u+\Lambda_n^c(k)\tfrac{\Gamma_\alpha}{J}\right)^2}.
\]

For the spectral components associated with $\Lambda_n^c$, an auxiliary estimate is obtained by replacing $\boldsymbol{\mathcal{L}}_n(u)$ in~\eqref{reconstruction formula} with a matrix $\boldsymbol{\mathcal{N}}_n(u)$ satisfying $\boldsymbol{\mathcal{N}}_n(u)\boldsymbol{\mathcal{G}}_n(u)=\boldsymbol{0}$. In particular, choosing $\boldsymbol{\mathcal{N}}_n(u)=\boldsymbol{0}$ corresponds to setting the reconstructed spectra to zero outside $\mathcal{J}$.

Let $\widehat{s}_p(t)$ denote the resulting reconstructed input signal with its spectrum set to zero outside $\mathcal{I}$, and define the reconstruction error as
\begin{equation*}
e_p(t)
=
s_p(t)-\widehat{s}_p(t),
\qquad p=1,\dots,P.
\end{equation*}
Let $E_{\alpha,p}(u)$ be the FrFT of $e_p(t)$ for $p=1,\dots,P$, and collect these FrFTs into the vector $\boldsymbol{E}_{\alpha}(u)=[E_{\alpha,1}(u),\dots,E_{\alpha,P}(u)]^{\mathsf T}$. Then the upper bound on the reconstruction error is given by the following theorem.

\begin{theorem}\label{band_mismatch_error_bound}
Assume that, for every \(1\leq n\leq N\) and every \(u\in[\xi_n,\xi_{n+1})\), the matrix \(\boldsymbol{\mathcal{G}}_n(u)\) admits a left inverse \(\boldsymbol{\mathcal{L}}_n(u)\), as defined above. Suppose that the true input spectra are supported on $\mathcal{I}$, the smallest interval containing the assumed multiband support $\mathcal{J}$, and that the constant $\Omega$ defined below is finite. Then the total error satisfies
\begin{equation}
\sum_{p=1}^{P}\int_{\mathbb{R}}|e_p(t)|^2\,\mathrm{d}t
\;\le\;
\Omega 
\sum_{p=1}^{P}\int_{\mathcal{I}\setminus\mathcal{J}}
\big|S_{\alpha,p}(u)\big|^2\,\mathrm{d}u,
\label{main_error_bound}
\end{equation}
where
\begin{equation*}
\Omega 
=
\max_{1\le n\le N}
\sup_{u\in[\xi_n,\xi_{n+1})}
\lambda_{\max}\!\Big(
\boldsymbol{M}_n(u)^{\mathsf H}\boldsymbol{M}_n(u)
+
\boldsymbol{F}_n(u)^{\mathsf H}\boldsymbol{F}_n(u)
\Big)
\end{equation*}
with
\begin{equation*}
\boldsymbol{M}_n(u)
=
\boldsymbol{\mathcal{L}}_n(u)\,\boldsymbol{\mathcal{G}}^{\mathrm c}_n(u),\qquad
\boldsymbol{F}_n(u)
=
\boldsymbol{\mathcal{N}}_n(u)\,\boldsymbol{\mathcal{G}}^{\mathrm c}_n(u)-\boldsymbol{I},
\end{equation*}
$\boldsymbol{\mathcal{N}}_n(u)$ being an arbitrary matrix such that
$\boldsymbol{\mathcal{N}}_n(u)\boldsymbol{\mathcal{G}}_n(u)=\boldsymbol{0}$, and $\lambda_{\max}(\cdot)$ denoting the largest eigenvalue. For any $n$ such that $\Lambda_n^c=\varnothing$, the corresponding term in the maximum defining $\Omega$ is taken to be zero.
\end{theorem}

The proof is given in ~\ref{proof_band_mismatch_error_bound}. 

The bound \eqref{main_error_bound} admits a direct interpretation: the reconstruction error is at most $\Omega$ times the total FrFT domain energy of the input signals that lies outside the assumed multiband support. The constant $\Omega$ depends  on the chosen sampling pattern and reconstruction operators, reflecting their influence on the reconstruction error bound.

\section{Stability under Perturbed DTFrFT Measurements}
\label{stability}

Throughout this section, we assume that the input spectra are supported on $\mathcal{J}$. The exact reconstruction in Section~\ref{Unified_Nonuniform_MIMO_FrFT_Sampling_Model} assumes ideal DTFrFT measurements. In practice, the measured DTFrFT vector may contain a perturbation. We therefore analyze the resulting reconstruction error and establish a stability bound for the proposed reconstruction scheme.

\subsection{Stability under perturbed DTFrFT measurements}

Suppose that the available DTFrFT measurement vector is perturbed according to
\begin{equation}
\widetilde{\mathbf Z}_{\alpha}^{d}(u)
=
\mathbf Z_{\alpha}^{d}(u)
+
\boldsymbol{\delta}_n(u),
\qquad
u\in[\xi_n,\xi_{n+1}),
\label{perturbed_Z}
\end{equation}
where
\[
\boldsymbol{\delta}_n(u)
\in
\mathbb C^{\sum_{q=1}^{Q}L_q}
\]
denotes an arbitrary perturbation vector that is square integrable with respect to $u$ on $[\xi_n,\xi_{n+1})$. In this section, we choose the Moore--Penrose pseudoinverse as the left inverse $\boldsymbol{\mathcal{L}}_n(u)$. The reconstruction obtained from the perturbed measurements is given by
\begin{equation*}
\widetilde{\mathbf S}_{\alpha}^{(n)}(u)
=
e^{-j\frac{\cot(\alpha)}{2}u^2}
\boldsymbol{\mathcal{L}}_n(u)
\widetilde{\mathbf Z}_{\alpha}^{d}(u).
\end{equation*}
For convenience of notation, define the minimum singular value margin
\begin{equation*}
\gamma_{\mathrm{stab}}
:=
\min_{1\leq n\leq N}
\inf_{u\in[\xi_n,\xi_{n+1})}
\sigma_{\min}
\left(
\boldsymbol{\mathcal{G}}_n(u)
\right).
\end{equation*}
Throughout this section, all minima over $n$ are taken only over those indices for which $\Lambda_n\neq\varnothing$. It is easy to see that if $\boldsymbol{\mathcal{G}}_n(u)$ has full column rank, then its minimum singular value is positive. Then, we have the following theorem.

\begin{theorem}
\label{stability_perturbed_measurements}
Suppose that $\boldsymbol{\mathcal{G}}_n(u)$ has full column rank
for $u\in[\xi_n,\xi_{n+1})$ and all $n=1,\ldots,N$, with $\gamma_{\mathrm{stab}}\geq\zeta>0$ for some constant $\zeta$. Then the reconstruction from the perturbed DTFrFT measurements in \eqref{perturbed_Z} satisfies
\begin{equation}
\left(
\sum_{p=1}^{P}
\left\|
\widetilde{s}_p-s_p
\right\|_2^2
\right)^{1/2}
\leq
\frac{1}{\gamma_{\mathrm{stab}}}
\left(
\sum_{n=1}^{N}
\int_{\xi_n}^{\xi_{n+1}}
\left\|
\boldsymbol{\delta}_n(u)
\right\|_2^2
\,du
\right)^{1/2},
\label{global_stability_bound}
\end{equation}
where $s_p(t)$ denotes the $p$-th original input signal and $\widetilde{s}_p(t)$ denotes its reconstruction obtained from the
perturbed DTFrFT measurements $\widetilde{\mathbf Z}_{\alpha}^{d}(u)$ in \eqref{perturbed_Z}.
\end{theorem}

The proof is given in~\ref{proof_stability}.

Theorem~\ref{stability_perturbed_measurements} shows that the reconstruction stability is governed by the minimum singular value margin of the effective MIMO aliasing matrices. A larger $\gamma_{\mathrm{stab}}$ yields a smaller upper bound on the reconstruction error for a given measurement perturbation, and therefore provides a natural criterion for stability-aware sampling design.

\subsection{Stability-aware sampling design}

The stability bound in Theorem~\ref{stability_perturbed_measurements} also provides a direct criterion for designing the nonuniform sampling configuration. Let
\[
\mathcal P
=
\left\{
L_q,d_{q,\kappa}
\right\}_{q=1,\kappa=1}^{Q,L_q}
\]
denote a sampling configuration satisfying the perfect reconstruction condition. For a fixed total sampling rate, the set of all sampling configurations satisfying the perfect reconstruction condition in Section~\ref{Unified_Nonuniform_MIMO_FrFT_Sampling_Model} and having a positive stability margin is denoted by $\mathcal P_{\mathrm{feas}}$.

For a given sampling configuration $\mathcal P$, the matrix $\boldsymbol{\mathcal G}_n(u)$ defined in Section~\ref{Unified_Nonuniform_MIMO_FrFT_Sampling_Model} depends on the number $L_q$ of periodic sampling sequences and the sampling offsets $d_{q,\kappa}$.
To make the effects of these two factors explicit, we denote the matrix by
\[
\boldsymbol{\mathcal G}_n(u;\mathcal P),
\qquad
u\in[\xi_n,\xi_{n+1}),
\]
where $n$ indexes the alias intervals.

For the reconstruction based on $\boldsymbol{\mathcal G}_n(u;\mathcal P)$, define the corresponding stability margin by
\begin{equation}
\gamma_{\mathrm{stab}}(\mathcal P)
:=
\min_{1\leq n\leq N}
\inf_{u\in[\xi_n,\xi_{n+1})}
\sigma_{\min}
\left(
\boldsymbol{\mathcal G}_n(u;\mathcal P)
\right).
\label{pattern_stability_margin}
\end{equation}
The quantity in \eqref{pattern_stability_margin} is determined by the smallest singular values over all alias intervals and frequencies under the given sampling configuration. In particular, a small value of $\gamma_{\mathrm{stab}}(\mathcal P)$ indicates that the corresponding aliasing matrix leads to a larger amplification of measurement perturbations in the reconstruction.

According to Theorem~\ref{stability_perturbed_measurements}, for a fixed total perturbation energy, the upper bound on the reconstruction error is inversely proportional to the stability margin. Hence, among feasible sampling configurations, it is desirable to maximize the minimum singular value margin rather than merely require the matrices to have full column rank. This leads to the following stability-aware sampling design criterion:
\begin{equation}
\mathcal P^\star
=
\underset{
\mathcal P\in\mathcal P_{\mathrm{feas}}
}{\operatorname{arg\,max}}
\;
\gamma_{\mathrm{stab}}(\mathcal P)
=
\underset{
\mathcal P\in\mathcal P_{\mathrm{feas}}
}{\operatorname{arg\,min}}
\;
\frac{1}{\gamma_{\mathrm{stab}}(\mathcal P)}.
\label{stability_aware_design}
\end{equation}

Equivalently, substituting \eqref{pattern_stability_margin} into \eqref{stability_aware_design}, we can obtain the optimal sampling configuration by solving the following max-min problem
\begin{equation}
\mathcal P^\star
=
\underset{
\mathcal P\in\mathcal P_{\mathrm{feas}}
}{\operatorname{arg\,max}}
\;
\min_{1\leq n\leq N}
\inf_{u\in[\xi_n,\xi_{n+1})}
\sigma_{\min}
\left(
\boldsymbol{\mathcal G}_n(u;\mathcal P)
\right).
\label{stability_maxmin}
\end{equation}
Thus, the sampling configuration is selected to maximize the smallest singular value encountered over all alias intervals and all frequencies. This criterion preserves the perfect reconstruction requirement while further favoring sampling patterns that yield improved reconstruction stability.

For a fixed sampling budget, different feasible choices of $\{d_{q,\kappa}\}$ may lead to different values of $\gamma_{\mathrm{stab}}(\mathcal P)$ even when they satisfy the same sampling rate condition. The criterion in \eqref{stability_maxmin} therefore provides a direct way to distinguish such sampling configurations according to their robustness to DTFrFT measurement perturbations. In particular, the preferred configuration is not determined solely by whether exact reconstruction is possible, but also by the stability of the reconstruction over the entire reconstruction region.

\section{Numerical Examples}
In this section, numerical experiments are conducted to validate the theoretical results and evaluate the reconstruction performance of the proposed method. We first demonstrate its advantages in reducing the total sampling rate and relaxing the sampling allocation constraints. We then verify the theoretical reconstruction error bound under spectrum mismodeling. Finally, we investigate the reconstruction stability under perturbed measurements, verify the theoretical stability bound, and compare the proposed method with the existing method of \cite{Ma2023MIMONonuniform}. 
\label{Numerical_Examples}

\subsection{Sampling rate and sampling allocation comparison experiment}

\label{numerical-sampling-rate}

We now give a numerical example that validates the sampling rate and sampling allocation conditions in Section~\ref{Unified_Nonuniform_MIMO_FrFT_Sampling_Model} and compares the proposed reconstruction formula~\eqref{reconstruction formula}  with the nonuniform MIMO sampling and reconstruction framework of ~\cite{Ma2023MIMONonuniform} under exactly the same input signals, channels and sampled data.

\paragraph*{Experimental setup}

\begin{figure}[!htp]
  \centering
  \includegraphics[width=\linewidth]{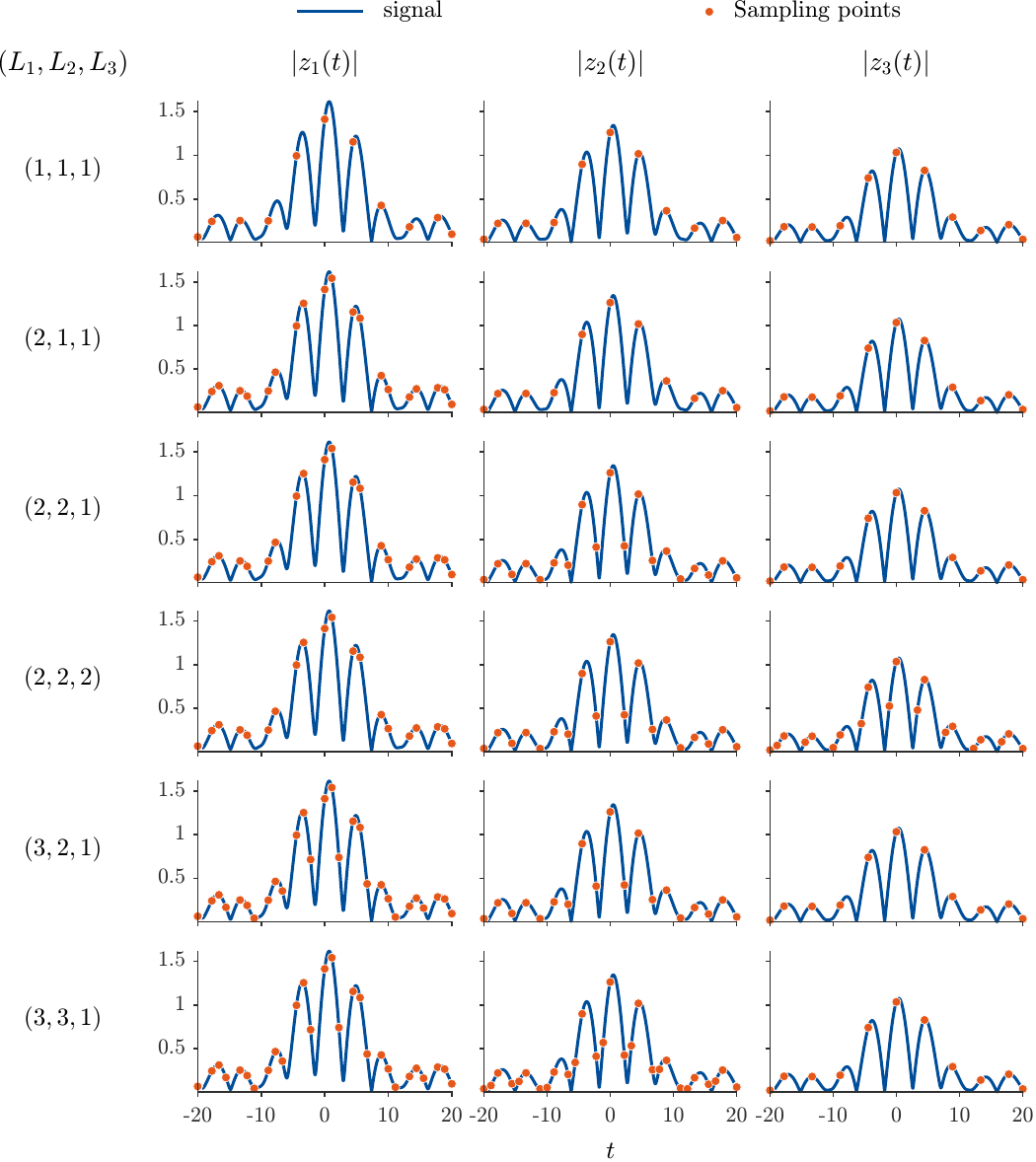}
  \caption{Sampling configurations of the three output channels. Each row corresponds to a different sampling configuration $(L_1,L_2,L_3)$, and the three columns display the magnitudes of the output signals 
$|z_1(t)|$, $|z_2(t)|$, and $|z_3(t)|$, respectively.}
  \label{sampling_structure}
\end{figure}

The fractional order and basic sampling parameters are fixed as
\begin{equation*}
  \alpha = \frac{\pi}{4}, \qquad
  J = 4, \qquad
  T_0 = \frac{\sqrt{2}\pi}{4}, \qquad
  \Gamma_\alpha = \frac{2\pi\sin\alpha}{T_0} = 4 ,
\end{equation*}
so that the fundamental aliasing interval is $[0,\Gamma_\alpha/J)=[0,1)$. There are $P=2$ input channels and $Q=3$ output channels. The input FrFT spectra are chosen as two disjoint subbands with width $B=0.4$,
\begin{align*}
  S_{\alpha,1}(u)
  &=
  \begin{cases}
    1 + 0.3\,\mathrm{e}^{j u}, & u\in[0,B),\\[0.1em]
    0.8 + 0.1\,\mathrm{e}^{-j 0.5(u-1)}, & u\in[1,1+B),\\[0.1em]
    0, & \text{otherwise},
  \end{cases}
  \\
  S_{\alpha,2}(u)
  &=
  \begin{cases}
    0.5\,\mathrm{e}^{-j 0.3u}, & u\in[0,B),\\[0.1em]
    0.9\,\mathrm{e}^{j 0.2(u-1)}, & u\in[1,1+B),\\[0.1em]
    0, & \text{otherwise}. 
  \end{cases}
\end{align*}
$\boldsymbol{H}(\xi)\in\mathbb{C}^{3\times 2}$ is given by
\begin{equation*}
 \boldsymbol{H}(\xi)
  =
  \begin{bmatrix}
    1 + 0.2\,\mathrm{e}^{-j \xi} &
    0.7\,\mathrm{e}^{-j 0.3\xi} \\
    0.6\,\mathrm{e}^{j 0.1\xi} &
    1 + 0.1\,\mathrm{e}^{-j 0.4\xi} \\
    0.5\,\mathrm{e}^{-j 0.2\xi} &
    0.9\,\mathrm{e}^{j 0.25\xi}
  \end{bmatrix}.
\end{equation*}
We consider the sampling configurations
\begin{equation*}
   (L_1,L_2,L_3)\in\{(1,1,1),(2,1,1),(2,2,1),(2,2,2),(3,2,1),(3,3,1)\},
\end{equation*}
with
\begin{equation*}
  d_{1,1}=0,\ d_{2,1}=0,\ d_{3,1}=0,\qquad
  d_{1,2}=1,\ d_{2,2}=2,\ d_{3,2}=3,\qquad
  d_{1,3}=2,\ d_{2,3}=3. 
\end{equation*}
For all the sampling configurations except $(1,1,1)$, the matrices $\boldsymbol{\mathcal{G}}_n(u)$ constructed in \eqref{G_n(u)} have full column rank on the relevant frequency intervals. For convenience, we use the Moore--Penrose pseudoinverse throughout the experiments. The sampling configurations of the three output channels are shown in Figure~\ref{sampling_structure}.

\begin{figure}[H]
  \centering
  \includegraphics[width=\linewidth]{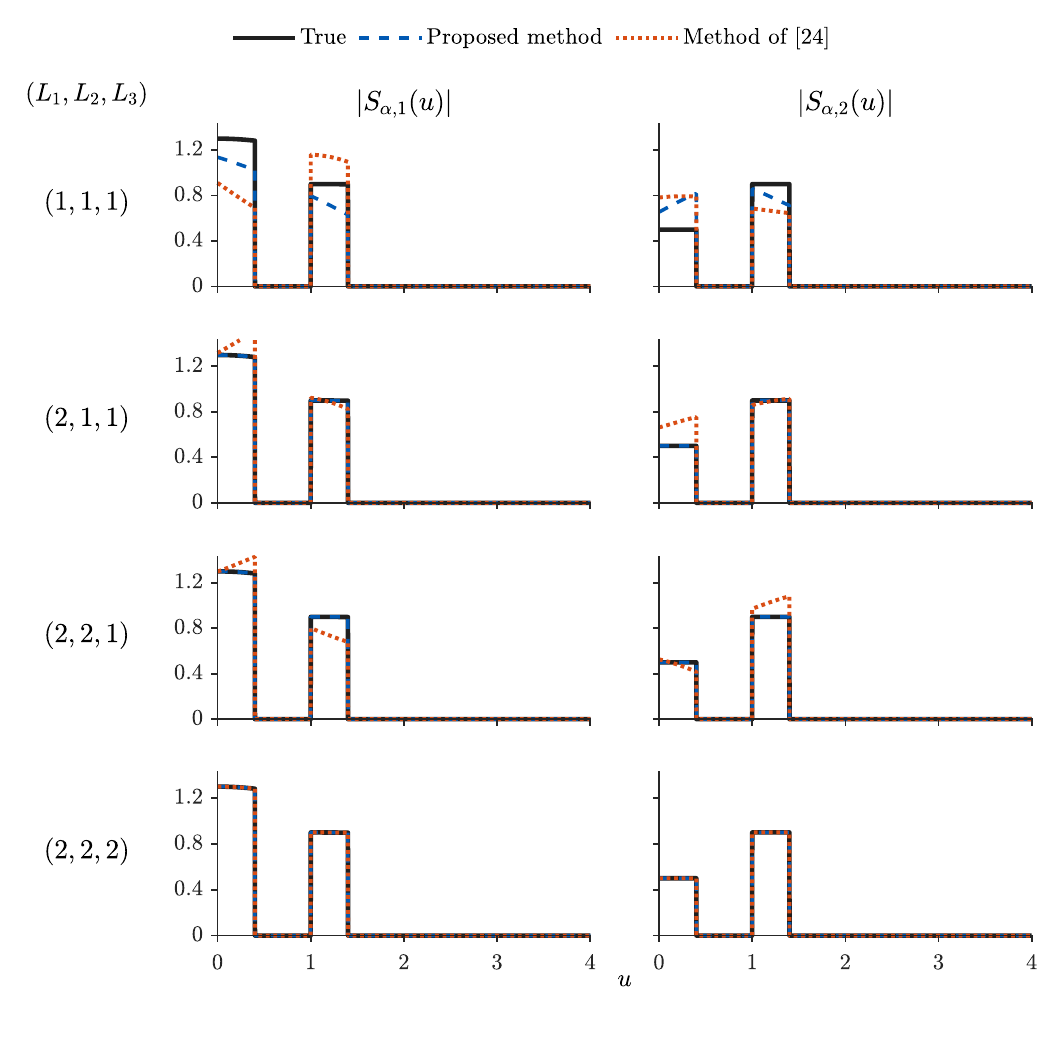}
  \caption{Reconstruction of the input spectra under four sampling configurations
  $(L_1,L_2,L_3) = (1,1,1)$, $(2,1,1)$, $(2,2,1)$, and $(2,2,2)$ for Channel~1 (left) and
  Channel~2 (right). Black: true spectrum; blue dashed: proposed method; red
  dotted: method of \cite{Ma2023MIMONonuniform}.}
  \label{spectra-compare}
\end{figure}
\begin{figure}[H]
  \centering
\includegraphics[width=0.8\linewidth]{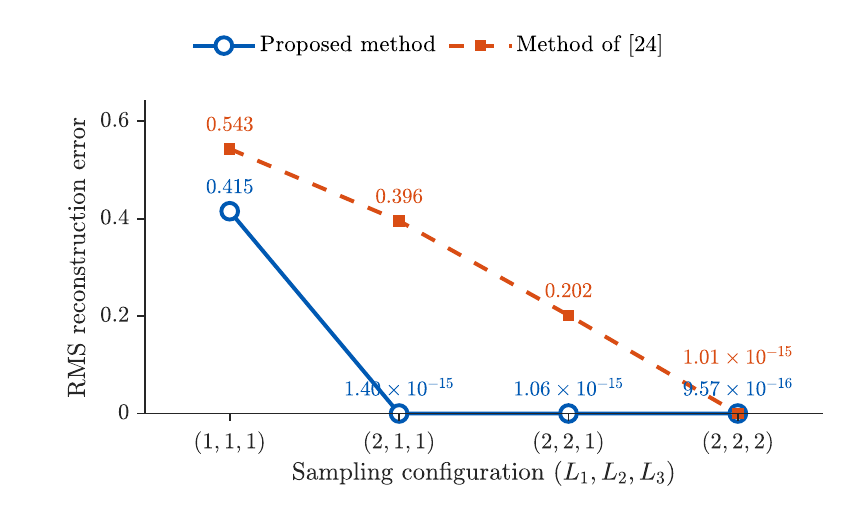}
  \caption{RMS reconstruction error of the two methods under the four sampling
  configurations $(L_1,L_2,L_3)=(1,1,1)$, $(2,1,1)$, $(2,2,1)$, and $(2,2,2)$. The RMS
  errors (Proposed method vs. Method of \cite{Ma2023MIMONonuniform}) are $0.415$ vs.\ $0.543$, $1.40\times10^{-15}$ vs.\
  $0.396$, $1.06\times10^{-15}$ vs.\ $0.202$, and $9.57\times10^{-16}$ vs.\
  $1.01\times10^{-15}$, respectively.}
  \label{rms-compare}
\end{figure}
\begin{figure}[H]
  \centering
  \includegraphics[width=\linewidth]{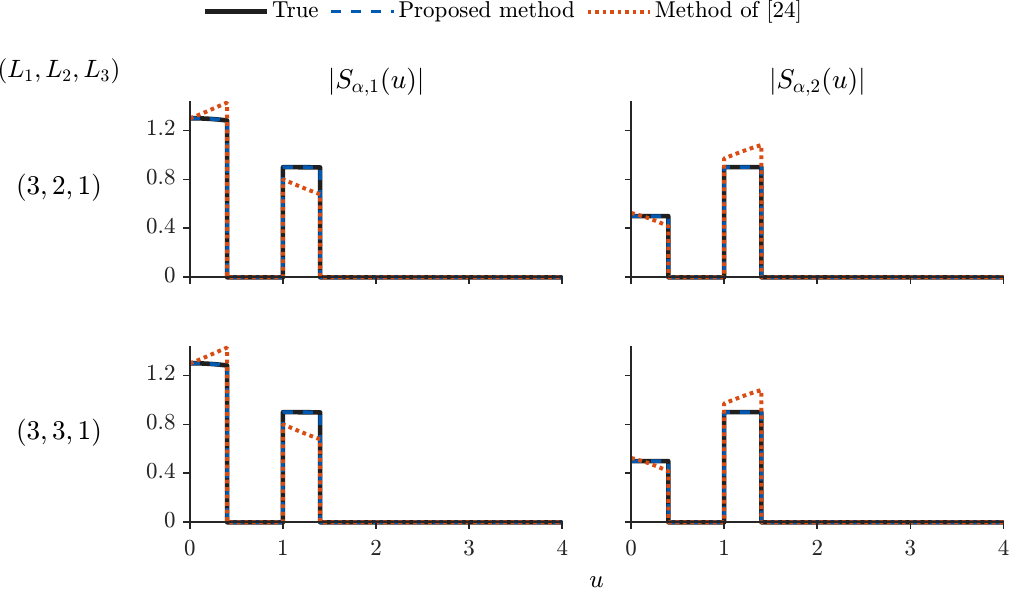}
  \caption{Reconstruction of the input spectra under two sampling configurations
  $(L_1,L_2,L_3) = (3,2,1)$ and $(3,3,1)$ for Channel~1 (left) and
  Channel~2 (right). Black: true spectrum; blue dashed: proposed method; red
  dotted: method of \cite{Ma2023MIMONonuniform}.}
  \label{spectra_flexibility_compare}
\end{figure}
The sampling rate of the overall MIMO system is
\begin{equation*}
  R_{\mathrm{samp}}
  = \frac{1}{J T_0}\sum_{q=1}^{3} L_q .
\end{equation*}
Therefore, the sampling rate is proportional to $\sum_{q=1}^{3} L_q$.

Folding the support modulo $\Gamma_\alpha/J=1$ yields $\Lambda_1=\{0,1\}$ on $[0,0.4)$ and $\Lambda_2=\emptyset$ on $[0.4,1)$. Since the sampling conditions are trivially
satisfied for $\Lambda_2=\emptyset$, we only need to consider $\Lambda_1$, for which $|\Lambda_1|=2$, $P|\Lambda_1|=4$ and $Q|\Lambda_1|=6$. Thus, our condition $\sum_q L_q \ge P|\Lambda_1|$ requires only $\sum_q L_q\ge4$, whereas the method in \cite{Ma2023MIMONonuniform} requires $\sum_q L_q \ge Q|\Lambda_1|=6$ and $L_q\ge|\Lambda_1|=2$ for each channel to ensure the existence of the left inverse of its effective MIMO aliasing matrix. However, to compare the reconstruction performance, if a matrix in the reconstruction algorithm of~\cite{Ma2023MIMONonuniform} has no left inverse, we use its Moore--Penrose pseudoinverse instead.

The configuration $(L_1,L_2,L_3)=(2,2,2)$ satisfies the sampling rate conditions of both methods. The configurations $(L_1,L_2,L_3)=(2,2,1)$ and $(2,1,1)$, whose total sampling rates are $\frac{5}{JT_0}$ and $\frac{4}{JT_0}$, respectively, still satisfy our condition but fall short of the minimum total sampling rate of $\frac{6}{JT_0}$ required by the method in \cite{Ma2023MIMONonuniform}. Moreover, the configurations $(L_1,L_2,L_3)=(3,2,1)$ and $(3,3,1)$ satisfy our condition but do not satisfy the per-channel sampling rate requirement of the method in \cite{Ma2023MIMONonuniform}. In both cases, the total sampling rate meets or exceeds the required minimum of $\frac{6}{JT_0}$, but $L_3=1<|\Lambda_1|=2$. These examples illustrate that our sampling rate condition is less restrictive, allowing a lower total sampling rate and greater flexibility in allocating sampling rates across channels.

\paragraph*{Experimental results}

Figures~\ref{spectra-compare} and~\ref{rms-compare} demonstrate the validity of the theoretical sampling rate conditions derived in Section~\ref{Unified_Nonuniform_MIMO_FrFT_Sampling_Model}. When $(L_1,L_2,L_3)=(1,1,1)$, the sampling rate falls below  $\frac{P|\Lambda_1|}{JT_0} $, resulting in noticeable distortion for both methods. For $(L_1,L_2,L_3)=(2,1,1)$ and $(2,2,1)$, the condition $\sum_q L_q\geq P|\Lambda_1|$ is satisfied, and the corresponding aliasing matrices have full column rank. Consequently, the proposed method achieves RMS errors close to machine precision. The reconstructed spectra are visually indistinguishable from the true ones. In contrast, the method of \cite{Ma2023MIMONonuniform}  exhibits significant reconstruction errors. Among the six configurations tested, only $(L_1,L_2,L_3)=(2,2,2)$, for which $\sum_q L_q=6$ and $L_q\ge2$ for all $q$, satisfies the sampling conditions of both methods. In this case, the two methods yield nearly identical reconstructions.    This example therefore confirms that, for the same MIMO system, the reconstruction method presented in this paper can attain perfect reconstruction at a strictly lower total sampling rate than the previous nonuniform MIMO FrFT reconstruction framework.

Figure~\ref{spectra_flexibility_compare} clearly verifies the sampling allocation conditions established in Section~\ref{Unified_Nonuniform_MIMO_FrFT_Sampling_Model}.  For the two configurations $(L_1,L_2,L_3)=(3,2,1)$ and $(3,3,1)$, the third channel satisfies $L_3=1<|\Lambda_1|=2$, so the sampling rate requirement of~\cite{Ma2023MIMONonuniform} is violated. In both cases, the method of~\cite{Ma2023MIMONonuniform} generates noticeable reconstruction errors.  In contrast, the proposed method achieves RMS errors close to machine precision, and the reconstructed spectra are visually indistinguishable from the true ones. These results demonstrate that the method in~\cite{Ma2023MIMONonuniform} relies on strict single channel constraints. Conversely, our sampling rate condition constrains only $\sum_{q=1}^{Q}L_q$, enabling oversampling in some channels to compensate for undersampling in others.

\subsection{Numerical Verification of the Spectrum Mismodeling Error Bound}
\label{numerical-band-mismatch}

This experiment verifies Theorem~\ref{band_mismatch_error_bound} by comparing the reconstruction error under spectrum mismodeling with the upper bound in~\eqref{main_error_bound}. We consider a MIMO system with $P=2$ inputs and $Q=3$ outputs. The basic parameters are set to
\begin{equation*}
\alpha=\frac{\pi}{4},\quad J=4,\quad
T_0=\frac{\sqrt{2}\pi}{4},\quad \Gamma_\alpha=4,
\end{equation*}
so that the fundamental aliasing interval is $[0,1)$. The assumed multiband support is $\mathcal{J}=[0,0.6)\cup[2.2,3)$, whereas the true input spectra are supported on $\mathcal{I}=[0,3)$, the smallest interval containing $\mathcal{J}$.

Motivated by raised-cosine spectral shaping in \cite{Ochiai2024PeakPower}, we define the spectral envelopes as
\begin{equation*}
W_{a,b,\delta}(u)=
\begin{cases}
\frac{1}{2}\left[1-\cos\left(\frac{\pi(u-a)}{\delta}\right)\right],
 & a\le u<a+\delta,\\
1, & a+\delta\le u\le b-\delta,\\
\frac{1}{2}\left[1-\cos\left(\frac{\pi(b-u)}{\delta}\right)\right],
 & b-\delta<u< b,\\
0, & \text{otherwise},
\end{cases}
\end{equation*}
and set $W_1(u)=W_{0,0.6,0.12}(u)$, $W_2(u)=W_{2.2,3,0.16}(u)$, and $W_c(u)=W_{0.6,2.2,0.20}(u)$. The two input spectra are specified as
\begin{equation*}
\begin{aligned}
S_{\alpha,p}(u;\rho)
={}&e^{j\cot(\alpha)\,u^2/2}
\Big[
a_{p,1}e^{-j\tau_{p,1}u\csc(\alpha)}W_1(u) 
 +a_{p,2}e^{-j\tau_{p,2}u\csc(\alpha)}W_2(u)\\
&+\rho b_p e^{-j\tau_{p,c}u\csc(\alpha)}W_c(u)
\Big],
\quad p=1,2,
\end{aligned}
\end{equation*}
where
\begin{equation*}
\begin{gathered}
\relax [a_{p,k}]_{2\times2}=
\begin{bmatrix}
1&0.85\\
0.75&1.05
\end{bmatrix},
\qquad
[b_p]_{2\times1}=
\begin{bmatrix}
0.80\\
0.70
\end{bmatrix},\\
\relax [\tau_{p,1},\tau_{p,2},\tau_{p,c}]_{p=1}^{2}
=
\begin{bmatrix}
0.30&0.70&0.40\\
0.55&0.15&0.80
\end{bmatrix}.
\end{gathered}
\end{equation*}
Here, $\rho$ controls the amplitude of the unmodeled component in $\mathcal I\setminus\mathcal J=\left[0.6,2.2\right)$, while the spectra within $\mathcal J$ remain unchanged.

The MIMO channel adopts the tapped delay line structure
in \cite[Sec.~5.2.2]{3GPP38753} and is specified by
\begin{equation*}
\begin{aligned}
\boldsymbol H(\xi)
={}&
\begin{bmatrix}
0.186398-0.076372j & 0.784860+0.463709j\\
-0.928074+0.064681j & 0.876266+0.823342j\\
-0.024583-0.402378j & -0.415622+0.244757j
\end{bmatrix}\\
&+e^{-j0.35\xi}
\begin{bmatrix}
-0.295333+0.183478j & -0.398268-0.317910j\\
-0.082258-0.434478j & 0.306709+0.372802j\\
0.214823+0.190318j & 0.234766-0.059771j
\end{bmatrix}\\
&+e^{-j0.90\xi}
\begin{bmatrix}
-0.441307+0.102688j & -0.409059-0.175851j\\
0.404591+0.062063j & 0.252286-0.157568j\\
0.568482+0.049158j & 0.315021+0.256766j
\end{bmatrix}\\
&+e^{-j1.50\xi}
\begin{bmatrix}
-0.168301-0.055799j & 0.211162+0.139612j\\
0.103241-0.169912j & 0.035294-0.047397j\\
-0.134700-0.224218j & 0.000457-0.016526j
\end{bmatrix}.
\end{aligned}
\end{equation*}
We consider three sampling configurations with
\begin{equation*}
(L_1,L_2,L_3)=(2,2,2),  \quad 
[d_{q,\kappa}]_{3\times2}
=
\begin{cases}
\begin{bmatrix}
0 & 1\\
0 & 2\\
1 & 3
\end{bmatrix}, & \text{Pattern A},\\[1em]
\begin{bmatrix}
0 & 1\\
0 & 2\\
0 & 3
\end{bmatrix}, & \text{Pattern B},\\[1em]
\begin{bmatrix}
0 & 1\\
1 & 2\\
2 & 3
\end{bmatrix}, & \text{Pattern C}.
\end{cases}
\end{equation*}

\begin{figure*}[!t]
\centering
\includegraphics[width=0.94\textwidth]{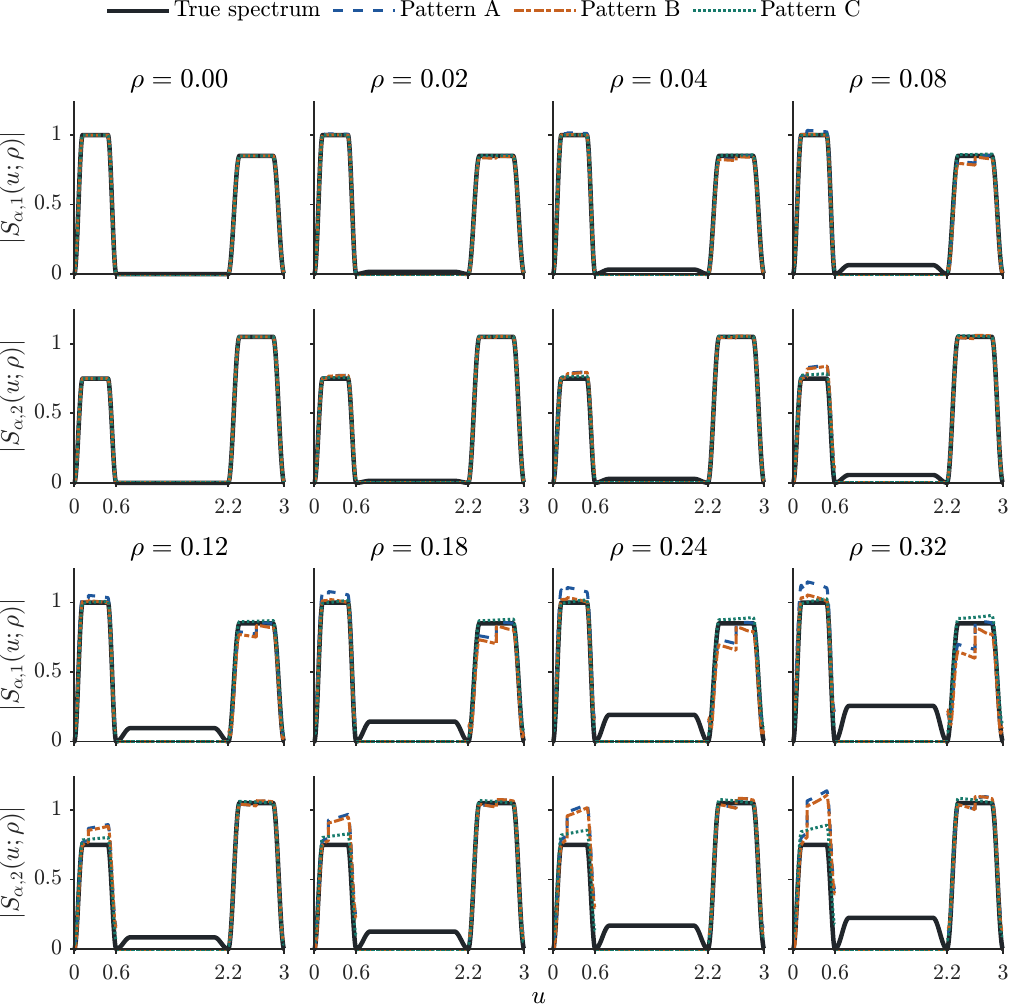}
\caption{True and reconstructed spectral magnitudes of the two input signals for $\rho=0$, $0.02$, $0.04$, $0.08$, $0.12$, $0.18$, $0.24$, and $0.32$. The horizontal and vertical axes represent FrFT frequency and spectral magnitude respectively. Black solid: true spectrum; colored curves: patterns A, B, and C.}
\label{mismatch-spectra}
\end{figure*}

Figure~\ref{mismatch-spectra} compares the true and reconstructed spectral magnitudes. It corresponds to the two input signals at eight values of $\rho$. When $\rho=0$, the reconstructed spectra match the
true spectra under all three sampling patterns. As $\rho$ increases, the out of band spectral component becomes more pronounced, accompanied by increasing reconstruction errors within the assumed bands. Among the three configurations, Pattern C generally provides the closest reconstruction to the true spectra. 

To verify the bound, we calculate the total squared reconstruction error
\begin{equation*}
\begin{aligned}
E_{\mathrm{actual}}(\rho)
&=\sum_{p=1}^{2}\int_{\mathcal I}
\left|
S_{\alpha,p}(u;\rho)-\widehat S_{\alpha,p}(u;\rho)
\right|^2\,\mathrm du,\\
E_{\mathrm{bound}}(\rho)
&=\Omega\sum_{p=1}^{2}
\int_{\mathcal I\setminus\mathcal J}
\left|S_{\alpha,p}(u;\rho)\right|^2
\,\mathrm du,
\end{aligned}
\end{equation*}
where $|S_{\alpha,p}(u;\rho)|$ and
$|\widehat S_{\alpha,p}(u;\rho)|$
denote the magnitudes of the true and reconstructed spectra respectively. 

\begin{figure*}[!htp]
\centering
\includegraphics[width=0.98\textwidth]{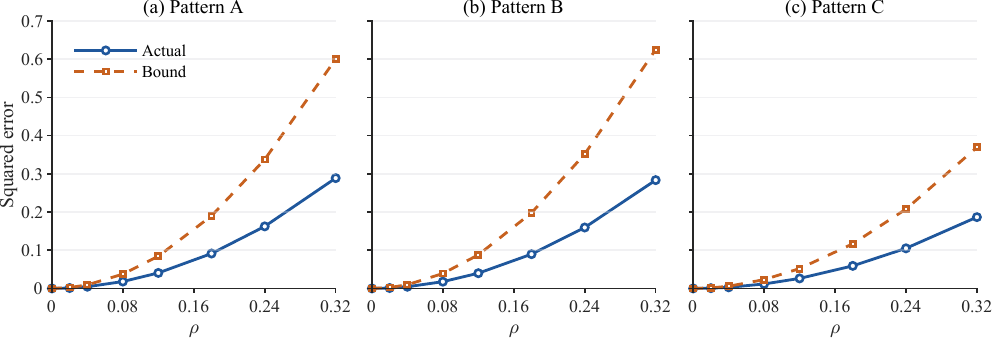}
\caption{Actual total squared reconstruction errors and their upper bounds versus the spectral mismatch amplitude $\rho$. From left to right: patterns A ($\Omega=3.84$), B ($\Omega=4.00$), and C ($\Omega=2.36$).}
\label{mismatch-bound}
\end{figure*}

Figure~\ref{mismatch-bound} compares the actual reconstruction error and its theoretical upper bound under three sampling configurations. As $\rho$ increases, both the actual error and the upper bound increase. For all three configurations, the actual error remains below the corresponding bound, which numerically verifies Theorem~\ref{band_mismatch_error_bound}. Moreover, according to Theorem~\ref{band_mismatch_error_bound}, the numerically evaluated values of $\Omega$ for Patterns A, B, and C are $3.84$, $4.00$, and $2.36$. Consistent with these values, Pattern C yields the smallest reconstruction error and upper bound. These results suggest that, for the same MIMO system and total sampling rate, the reconstruction error caused by spectrum mismodeling can be better controlled by selecting a sampling pattern with a smaller $\Omega$.

\subsection{Stability under perturbed measurements}

We conduct numerical experiments to evaluate the stability of the proposed reconstruction method with respect to perturbations in the DTFrFT measurements.  The signal spectra, MIMO system, and sampling offsets are the same as those described in Section~\ref{numerical-sampling-rate}, with the additional offset $d_{1,4}=3$ for $(L_1,L_2,L_3)=(4,1,1)$.  We first investigate the reconstruction performance of the proposed method under different sampling rates. Next, we identify more stable sampling configurations by comparing $\gamma_{\mathrm{stab}}(\mathcal P)$ with different feasible choices of ${d_{q,\kappa}}$ under the same sampling rate condition.  We then numerically verify the stability bound established in Theorem~\ref{stability_perturbed_measurements} under different levels of Gaussian measurement perturbations. Finally, we compare the proposed method with the method in \cite{Ma2023MIMONonuniform} under the same sampling configuration and measurement perturbation level.

\subsubsection{Stability under different sampling rates}

To investigate the reconstruction performance of the proposed method in the presence of measurement perturbations, we consider three sampling configurations,
\[
(L_1,L_2,L_3)\in\left\{(2,1,1),\,(2,2,1),\,(2,2,2)\right\},
\]
which correspond to total sampling rates of $\frac{4}{JT_0}$, $\frac{5}{JT_0}$, and $\frac{6}{JT_0}$, respectively.

For each sampling configuration, we perform $50$ independent Monte Carlo trials. In each trial, we add a circularly symmetric complex Gaussian perturbation to the DTFrFT measurement vector, with its scale proportional to   the $\ell^2$ norm of the corresponding noiseless measurement vector. Specifically,
\[
\boldsymbol{\delta}_n(u)=\frac{\varepsilon\|\mathbf Z_{\alpha}^{d}(u)\|_2}{\sqrt{\sum_{q=1}^{Q}L_q}}\mathbf w_n(u),
\]
where $\mathbf w_n(u)\sim\mathcal{CN}(\mathbf 0,\mathbf I)$ and $\varepsilon$ denotes the relative perturbation level.

To visualize the reconstruction results, we construct two-dimensional heatmaps in the complex plane for the true and reconstructed spectral values. Specifically, the real and imaginary parts of each complex spectral value are taken as the horizontal and vertical coordinates, respectively. The displayed region of the complex plane is divided uniformly into $80\times80$ bins, and the number of spectral points falling into each bin is counted. For the reconstructed spectra, the spectral points obtained from all $50$ Monte Carlo trials are pooled. The bin counts are first normalized by dividing the count of each bin by the sum of the counts over all bins. The heatmap value is then obtained by taking the base-10 logarithm of the resulting normalized density after adding $10^{-8}$ to avoid taking the logarithm of zero, i.e.,
\[
\log_{10}\left(\frac{\text{number of spectral points in a given bin}}{\text{total number of spectral points}}+10^{-8}\right).
\]
Thus, a larger heatmap value indicates that a larger proportion of spectral points is concentrated in the corresponding region of the complex plane.

\begin{figure}[t]
    \centering
    \includegraphics[width=\linewidth]{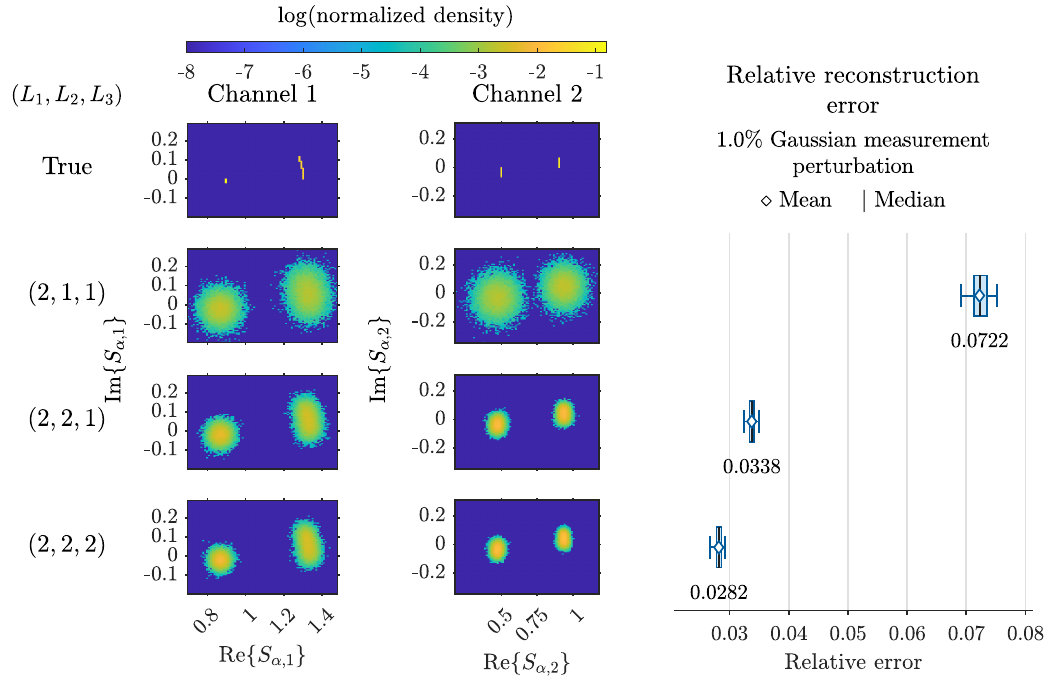}
    \caption{Complex plane heatmaps of the true and reconstructed FrFT spectra 
and boxplots of the relative reconstruction errors under the proposed 
method for the sampling configurations $(L_1,L_2,L_3)=(2,1,1)$, $(2,2,1)$, and $(2,2,2)$, with corresponding $1/\gamma_{\mathrm{stab}}$ values of $8.51$, $3.94$, and $3.48$, under $1.0\%$ Gaussian measurement perturbation. The boxplots summarize the relative reconstruction errors over $50$ Monte Carlo trials. }
    \label{stability_heatmap_and_boxplots}
\end{figure}

The reconstructed spectra obtained by the proposed method are illustrated in Figure~\ref{stability_heatmap_and_boxplots}. As depicted in the figure, the reconstructed spectral points remain concentrated around the true spectral points for all three sampling configurations, and this concentration becomes more pronounced as the total sampling rate increases. The figure further shows the relative reconstruction errors over the $50$ Monte Carlo trials. The reconstruction errors generally decrease across the three sampling configurations, consistent with the reduction in $1/\gamma_{\mathrm{stab}}$ from $8.51$ to $3.94$ and then to $3.48$. These results agree with the theoretical stability analysis and suggest improved robustness to DTFrFT measurement perturbations at higher total sampling rates.

\subsubsection{Stability under Different Sampling Configurations at a Fixed Sampling Rate}

\begin{figure}[!htp]
    \centering
    \includegraphics[width=0.90\linewidth]
    {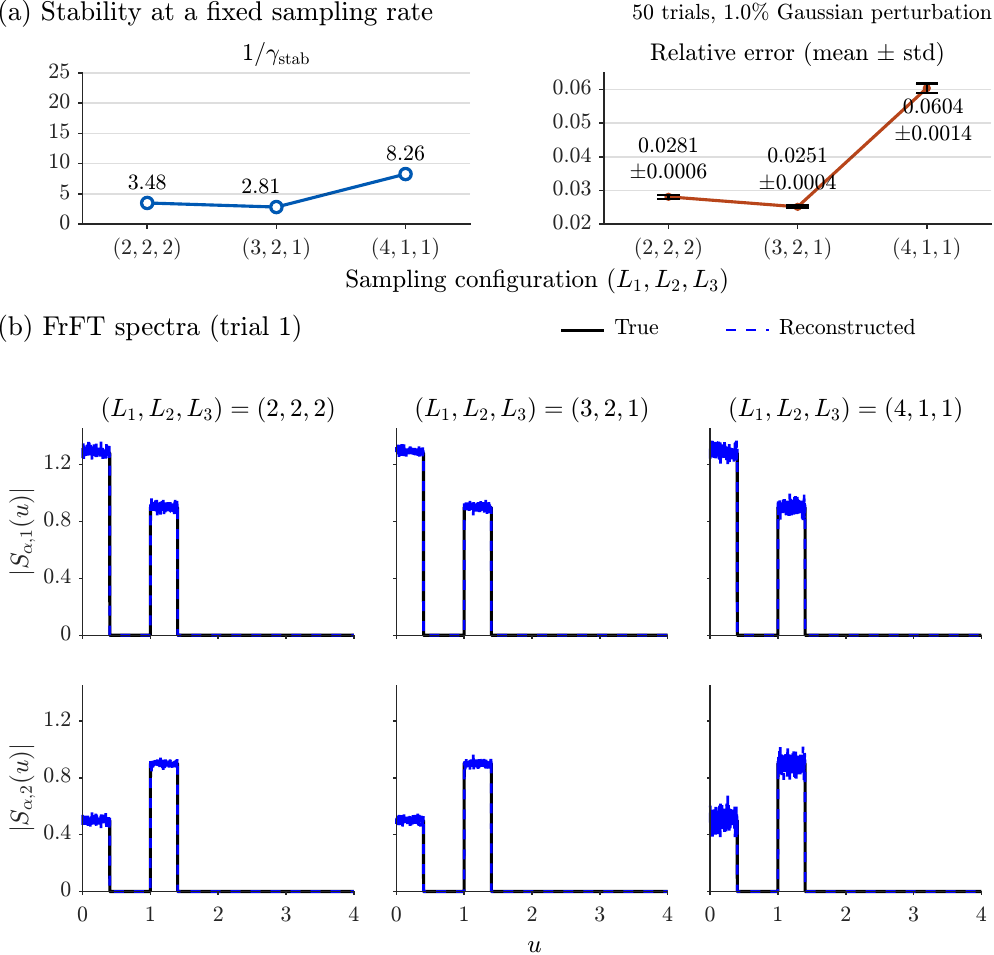}
    \caption{Comparison of three sampling configurations at the same sampling rate: (a) $1/\gamma_{\mathrm{stab}}$ and mean relative reconstruction error; (b) true and reconstructed input FrFT spectra under three sampling configurations in a trial. }
    \label{stability_fixed_rate_configs}
\end{figure}

To show that choosing an appropriate sampling configuration can improve the reconstruction stability of the proposed method at a fixed total sampling rate, we consider three configurations,
\[
(L_1,L_2,L_3)\in\left\{(2,2,2),\,(3,2,1),\,(4,1,1)\right\}.
\]
All three configurations have the same total sampling rate of $\frac{6}{JT_0}$ since $L_1+L_2+L_3=6$. We compare the corresponding values of $1/\gamma_{\mathrm{stab}}$ and the reconstruction errors.

Figure~\ref{stability_fixed_rate_configs}(a) shows that the sampling configuration affects both the value of $1/\gamma_{\mathrm{stab}}$ and the reconstruction error at a fixed total sampling rate. Among the three configurations, $(L_1,L_2,L_3)=(3,2,1)$ yields the smallest value of $1/\gamma_{\mathrm{stab}}$ and the lowest mean relative reconstruction error. To further examine the reconstruction performance, we compare the true and reconstructed spectra for the same three configurations in Figure~\ref{stability_fixed_rate_configs}(b). Among these three configurations, only $(L_1,L_2,L_3)=(2,2,2)$ satisfies condition~\eqref{ma-per-branch-condition} for perfect reconstruction by the method in~\cite{Ma2023MIMONonuniform}. These results show that the proposed method offers greater flexibility in selecting sampling configurations, which can lead to more robust reconstruction in the presence of measurement perturbations.

\subsubsection{Numerical Verification of Theorem~\ref{stability_perturbed_measurements}}

\begin{figure}[!htp]
    \centering
    \includegraphics[width=\linewidth]{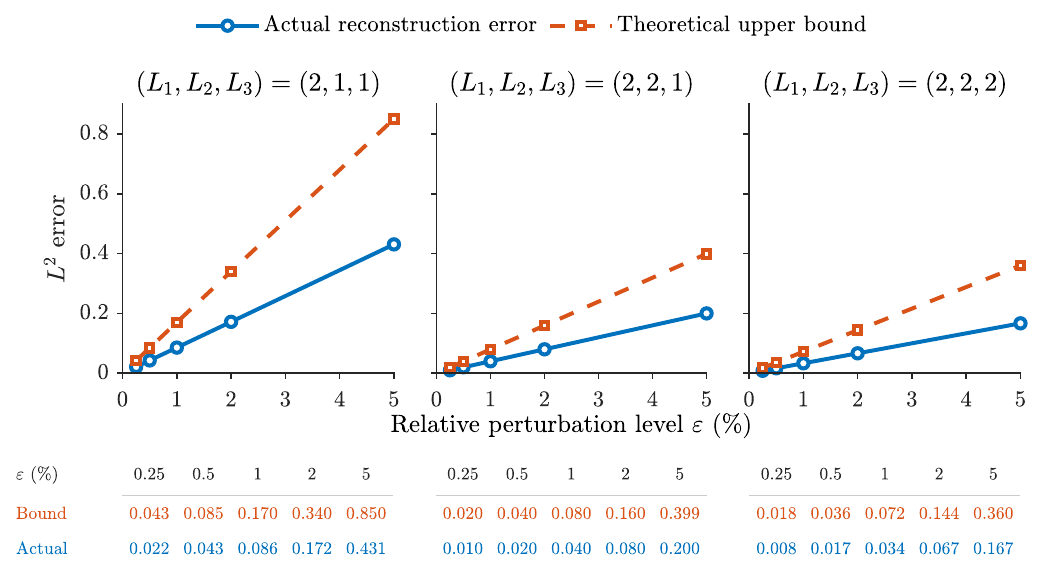}
    \caption{Numerical verification of the stability bound under different
    perturbation levels. The actual reconstruction errors and the
    corresponding theoretical upper bounds are shown for the sampling
    configurations $(2,1,1)$, $(2,2,1)$, and $(2,2,2)$.}
    \label{stability_bound_verification}
\end{figure}

Figure~\ref{stability_bound_verification} numerically verifies Theorem~\ref{stability_perturbed_measurements}, showing that for all three sampling configurations, the reconstruction error increases with the perturbation level while remaining below the theoretical upper bound.

\subsubsection{Comparison with the method of \cite{Ma2023MIMONonuniform}}

\begin{figure}[!htp]
    \centering
    \includegraphics[width=\linewidth]{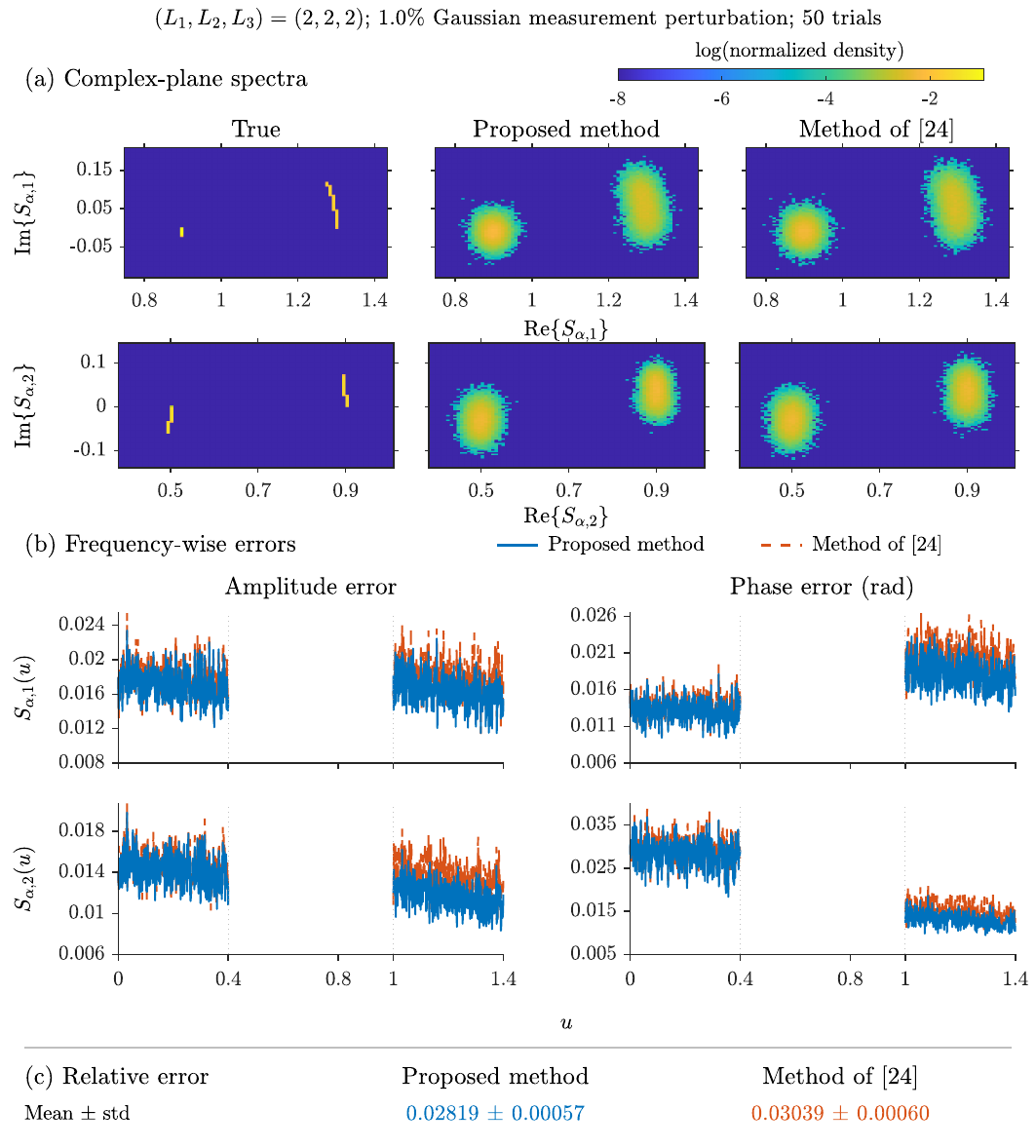}
    \caption{Comparison of the proposed method and the method of
\cite{Ma2023MIMONonuniform} under $(L_1,L_2,L_3)=(2,2,2)$
with $1.0\%$ Gaussian measurement perturbation:
(a) complex-plane heatmaps of the true and reconstructed FrFT spectra; (b) amplitude and phase errors over the two occupied FrFT spectral bands; (c) relative reconstruction errors reported as mean $\pm$ standard deviation over $50$ Monte Carlo trials. }
    \label{stability__comparison_with_[24]}
\end{figure}

We next compare the proposed method with the method of~\cite{Ma2023MIMONonuniform} under the sampling configuration $(L_1,L_2,L_3)=(2,2,2)$. The distributions of the reconstructed spectra in the complex plane are shown in Figure~\ref{stability__comparison_with_[24]}(a). The first and second rows correspond to the first and second input channels, respectively. As depicted in the figure, the reconstructed spectral points obtained by the proposed method remain relatively concentrated around the true spectral points, while those obtained by the method of~\cite{Ma2023MIMONonuniform} exhibit a somewhat larger spread. This indicates that the proposed method may be less sensitive to DTFrFT measurement perturbations.

To further compare the two methods, we show the amplitude and phase errors over the two occupied spectral bands in Figure~\ref{stability__comparison_with_[24]}(b). We can see that the proposed method generally yields smaller amplitude and phase errors over these two spectral bands. The difference is also reflected in the overall reconstruction performance shown in Figure~\ref{stability__comparison_with_[24]}(c), where the proposed method achieves a lower mean relative reconstruction error under the same measurement perturbations. These results provide numerical support for the stability analysis and suggest that the proposed reconstruction scheme can offer improved robustness to DTFrFT measurement perturbations.

\section{Conclusion}

\label{Conclusion}

This paper develops a unified framework for periodically nonuniform MIMO sampling and reconstruction of multiband signals in the FrFT domain. We obtain a closed-form frequency domain reconstruction formula for the input spectra. A key outcome of this unified formulation is a more flexible and less restrictive sampling requirement. Specifically, the sampling rate requirement for perfect reconstruction depends only on the total number of periodic sampling sequences across channels, so that oversampling on some outputs can compensate for undersampling on others. At the same time, the proposed method can achieve exact reconstruction with a reduced overall sampling burden compared with the existing FrFT domain MIMO sampling method. These results demonstrate the advantages of the proposed method in improving sampling efficiency and supporting MIMO systems with different sampling configurations.

Beyond the ideal multiband setting, we quantify the effect of spectrum mismodeling by deriving an upper bound on the reconstruction error when the spectral support of the inputs is underestimated during reconstruction. We further establish a reconstruction stability bound in the presence of DTFrFT measurement perturbations, showing that the reconstruction error bound is governed by the minimum singular value margin and can be effectively reduced through stability-aware sampling designs. Numerical experiments support the theoretical analysis.

\section*{Acknowledgments}
This work was supported in part by the National Natural Science Foundation of China under Grants No. 12401698 and No. 12371527.

\appendix

\section{Proof of Theorem~\ref{band_mismatch_error_bound}}
\label{proof_band_mismatch_error_bound}
\begin{proof}
The FrFT of order $\alpha$ is a unitary operator on $L^2(\mathbb{R})$. Hence, for each $p=1,\dots,P$, we have
\begin{equation*}
\int_{-\infty}^{\infty}|e_p(t)|^2\,\mathrm{d}t
=
\int_{-\infty}^{\infty}|E_{\alpha,p}(u)|^2\,\mathrm{d}u.
\end{equation*}
Summing over $p$ yields
\begin{equation}
\sum_{p=1}^{P}\int_{-\infty}^{\infty}|e_p(t)|^2\,\mathrm{d}t
=
\int_{-\infty}^{\infty}\|\boldsymbol{E}_{\alpha}(u)\|_2^2\,\mathrm{d}u.
\label{FrFT_energy}
\end{equation}

Fix an index $n$ and $u\in[\xi_n,\xi_{n+1})$. The measurement model with mismatch \eqref{measurement_model_mismatch} can be written as
\begin{equation*}
\boldsymbol{Z}^{\mathrm d}_{\alpha}(u)
=\mathrm{e}^{j\cot(\alpha)u^{2}/2}
[\boldsymbol{\mathcal{G}}_n(u)\,
\boldsymbol{S}^{(n),\mathrm{in}}_{\alpha}(u)
+
\boldsymbol{\mathcal{G}}^{\mathrm c}_n(u)\,
\boldsymbol{S}^{(n),\mathrm{out}}_{\alpha}(u)].
\end{equation*}
The reconstruction algorithm produces an estimate of the main component via
\begin{equation*}
\widehat{\boldsymbol{S}}^{(n),\mathrm{in}}_{\alpha}(u)
=\mathrm{e}^{-j\cot(\alpha)u^{2}/2}
\boldsymbol{\mathcal{L}}_n(u)\,
\boldsymbol{Z}^{\mathrm d}_{\alpha}(u).
\end{equation*}
At the same time, one may form an auxiliary estimate of the complementary component by applying
a matrix $\boldsymbol{\mathcal{N}}_n(u)$ to the same data:
\begin{equation*}
\widehat{\boldsymbol{S}}^{(n),\mathrm{out}}_{\alpha}(u)
=\mathrm{e}^{-j\cot(\alpha)u^{2}/2}
\boldsymbol{\mathcal{N}}_n(u)\,
\boldsymbol{Z}^{\mathrm d}_{\alpha}(u).
\end{equation*}
Collecting both parts into a single vector, we have
\begin{equation*}
\begin{bmatrix}
\widehat{\boldsymbol{S}}^{(n),\mathrm{in}}_{\alpha}(u)\\[0.2em]
\widehat{\boldsymbol{S}}^{(n),\mathrm{out}}_{\alpha}(u)
\end{bmatrix}
=\mathrm{e}^{-j\cot(\alpha)u^{2}/2}
\begin{bmatrix}
\boldsymbol{\mathcal{L}}_n(u)\\[0.2em]
\boldsymbol{\mathcal{N}}_n(u)
\end{bmatrix}
\boldsymbol{Z}^{\mathrm d}_{\alpha}(u).
\end{equation*}
Inserting the measurement model yields
\begin{equation*}
\begin{bmatrix}
\widehat{\boldsymbol{S}}^{(n),\mathrm{in}}_{\alpha}(u)\\[0.2em]
\widehat{\boldsymbol{S}}^{(n),\mathrm{out}}_{\alpha}(u)
\end{bmatrix}
=
\underbrace{
\begin{bmatrix}
\boldsymbol{\mathcal{L}}_n(u)\boldsymbol{\mathcal{G}}_n(u) &
\boldsymbol{\mathcal{L}}_n(u)\boldsymbol{\mathcal{G}}^{\mathrm c}_n(u)\\[0.2em]
\boldsymbol{\mathcal{N}}_n(u)\boldsymbol{\mathcal{G}}_n(u) &
\boldsymbol{\mathcal{N}}_n(u)\boldsymbol{\mathcal{G}}^{\mathrm c}_n(u)
\end{bmatrix}
}_{\triangleq\,\boldsymbol{\mathcal{T}}_n(u)}
\begin{bmatrix}
\boldsymbol{S}^{(n),\mathrm{in}}_{\alpha}(u)\\[0.2em]
\boldsymbol{S}^{(n),\mathrm{out}}_{\alpha}(u)
\end{bmatrix}.
\end{equation*}
By construction, $\boldsymbol{\mathcal{L}}_n(u)\boldsymbol{\mathcal{G}}_n(u)=\boldsymbol{I}$ and $\boldsymbol{\mathcal{N}}_n(u)\boldsymbol{\mathcal{G}}_n(u)=\boldsymbol{0}$.
With this choice the block matrix takes the form
\begin{equation*}
\boldsymbol{\mathcal{T}}_n(u)
=
\begin{bmatrix}
\boldsymbol{I} & \boldsymbol{M}_n(u)\\[0.2em]
\boldsymbol{0} & \boldsymbol{F}_n(u)+\boldsymbol{I}
\end{bmatrix},
\end{equation*}
where
\begin{equation*}
\boldsymbol{M}_n(u)
=
\boldsymbol{\mathcal{L}}_n(u)\boldsymbol{\mathcal{G}}^{\mathrm c}_n(u),\qquad
\boldsymbol{F}_n(u)
=
\boldsymbol{\mathcal{N}}_n(u)\boldsymbol{\mathcal{G}}^{\mathrm c}_n(u)-\boldsymbol{I}.
\end{equation*}

The true stacked vector is $\big[\boldsymbol{S}^{(n),\mathrm{in}}_{\alpha}(u)^{\mathsf T},\boldsymbol{S}^{(n),\mathrm{out}}_{\alpha}(u)^{\mathsf T}\big]^{\mathsf T}$. Subtracting this vector from its estimate gives
\begin{equation}
\begin{bmatrix}
\widehat{\boldsymbol{S}}^{(n),\mathrm{in}}_{\alpha}(u)
-
\boldsymbol{S}^{(n),\mathrm{in}}_{\alpha}(u)\\[0.2em]
\widehat{\boldsymbol{S}}^{(n),\mathrm{out}}_{\alpha}(u)
-
\boldsymbol{S}^{(n),\mathrm{out}}_{\alpha}(u)
\end{bmatrix}
=
\begin{bmatrix}
\boldsymbol{M}_n(u)\\[0.2em]
\boldsymbol{F}_n(u)
\end{bmatrix}
\boldsymbol{S}^{(n),\mathrm{out}}_{\alpha}(u).
\label{block_error}
\end{equation}

Let
\begin{equation*}
\boldsymbol{C}_n(u)
=
\begin{bmatrix}
\boldsymbol{M}_n(u)\\[0.2em]
\boldsymbol{F}_n(u)
\end{bmatrix}.
\end{equation*}
From~\eqref{block_error},
\begin{equation*}
\left\|
\begin{bmatrix}
\widehat{\boldsymbol{S}}^{(n),\mathrm{in}}_{\alpha}(u)
-
\boldsymbol{S}^{(n),\mathrm{in}}_{\alpha}(u)\\[0.2em]
\widehat{\boldsymbol{S}}^{(n),\mathrm{out}}_{\alpha}(u)
-
\boldsymbol{S}^{(n),\mathrm{out}}_{\alpha}(u)
\end{bmatrix}
\right\|_2^2
=
\big\|\boldsymbol{C}_n(u)\boldsymbol{S}^{(n),\mathrm{out}}_{\alpha}(u)\big\|_2^2
\le
\lambda_{\max}\!\big(\boldsymbol{C}_n(u)^{\mathsf H}\boldsymbol{C}_n(u)\big)
\,
\big\|\boldsymbol{S}^{(n),\mathrm{out}}_{\alpha}(u)\big\|_2^2.
\end{equation*}
Noting that
$\boldsymbol{C}_n(u)^{\mathsf H}\boldsymbol{C}_n(u)
=
\boldsymbol{M}_n(u)^{\mathsf H}\boldsymbol{M}_n(u)
+
\boldsymbol{F}_n(u)^{\mathsf H}\boldsymbol{F}_n(u)$, we obtain
\begin{equation*}
\big\|\boldsymbol{C}_n(u)\boldsymbol{S}^{(n),\mathrm{out}}_{\alpha}(u)\big\|_2^2
\le
\Omega 
\,
\big\|\boldsymbol{S}^{(n),\mathrm{out}}_{\alpha}(u)\big\|_2^2,
\end{equation*}
with $\Omega $ given in the statement of the theorem.
Combining this with~\eqref{FrFT_energy} , we have
\begin{equation*}
\begin{aligned}
\sum_{p=1}^{P}\int_{-\infty}^{\infty}|e_p(t)|^2\,\mathrm{d}t
&=
\int_{-\infty}^{\infty}\|\boldsymbol{E}_{\alpha}(u)\|_2^2\,\mathrm{d}u \\
&=
\sum_{n=1}^{N}\int_{\xi_n}^{\xi_{n+1}}
\left\|\begin{bmatrix}
\widehat{\boldsymbol{S}}^{(n),\mathrm{in}}_{\alpha}(u)
-
\boldsymbol{S}^{(n),\mathrm{in}}_{\alpha}(u)\\[0.2em]
\widehat{\boldsymbol{S}}^{(n),\mathrm{out}}_{\alpha}(u)
-
\boldsymbol{S}^{(n),\mathrm{out}}_{\alpha}(u)
\end{bmatrix}\right\|_2^2\,\mathrm{d}u \\
&\le
\Omega 
\sum_{n=1}^{N}
\int_{\xi_n}^{\xi_{n+1}}
\big\|\boldsymbol{S}^{(n),\mathrm{out}}_{\alpha}(u)\big\|_2^2\,\mathrm{d}u \\
&\le
\Omega 
\sum_{p=1}^{P}
\int_{\mathcal{I}\setminus\mathcal{J}}
\big|S_{\alpha,p}(u)\big|^2\,\mathrm{d}u, 
\end{aligned}
\end{equation*}
which completes the proof of Theorem~\ref{band_mismatch_error_bound}. This proof is inspired by \cite{Venkataramani2000MultibandError}. 
\end{proof} 

\section{Proof of Theorem~\ref{stability_perturbed_measurements}}
\label{proof_stability}

\begin{proof}
For
$u\in[\xi_n,\xi_{n+1})$, the perturbed DTFrFT measurement is given by
\eqref{perturbed_Z}. Therefore,
\begin{equation*}
\widetilde{\mathbf S}_{\alpha}^{(n)}(u)
=
e^{-j\frac{\cot(\alpha)}{2}u^2}
\boldsymbol{\mathcal L}_n(u)
\widetilde{\mathbf Z}_{\alpha}^{d}(u).
\end{equation*}
Substituting
\[
\widetilde{\mathbf Z}_{\alpha}^{d}(u)
=
\mathbf Z_{\alpha}^{d}(u)
+
\boldsymbol{\delta}_n(u)
\]
and using the ideal sampling relation, we obtain
\begin{equation*}
\begin{aligned}
\widetilde{\mathbf S}_{\alpha}^{(n)}(u)
-
\mathbf S_{\alpha}^{(n)}(u)
=
e^{-j\frac{\cot(\alpha)}{2}u^2}
\boldsymbol{\mathcal L}_n(u)
\boldsymbol{\delta}_n(u).
\end{aligned}
\end{equation*}

Since
\[
\left|
e^{-j\frac{\cot(\alpha)}{2}u^2}
\right|
=1,
\]
it follows that
\begin{equation*}
\left\|
\widetilde{\mathbf S}_{\alpha}^{(n)}(u)
-
\mathbf S_{\alpha}^{(n)}(u)
\right\|_2^2
\leq
\left\|
\boldsymbol{\mathcal L}_n(u)
\right\|_2^2
\left\|
\boldsymbol{\delta}_n(u)
\right\|_2^2.
\end{equation*}
If $\Lambda_n=\varnothing$, the corresponding reconstruction error is zero. For $\Lambda_n\neq\varnothing$, since $\boldsymbol{\mathcal{G}}_n(u)$ has full column rank and $\boldsymbol{\mathcal{L}}_n(u)$ is its Moore--Penrose pseudoinverse, we have
\[
\left\|
\boldsymbol{\mathcal L}_n(u)
\right\|_2
=
\frac{1}{
\sigma_{\min}
\left(
\boldsymbol{\mathcal G}_n(u)
\right)
}
\leq
\frac{1}{\gamma_{\mathrm{stab}}}.
\]
Hence,
\begin{equation*}
\left\|
\widetilde{\mathbf S}_{\alpha}^{(n)}(u)
-
\mathbf S_{\alpha}^{(n)}(u)
\right\|_2^2
\leq
\frac{1}{\gamma_{\mathrm{stab}}^2}
\left\|
\boldsymbol{\delta}_n(u)
\right\|_2^2.
\end{equation*}

Integrating over
$[\xi_n,\xi_{n+1})$ and summing over $n=1,\ldots,N$ gives
\begin{equation}
\left\|
\widetilde{\mathbf S}_{\alpha}
-
\mathbf S_{\alpha}
\right\|_{L_2}^2
\leq
\frac{1}{\gamma_{\mathrm{stab}}^2}
\sum_{n=1}^{N}
\int_{\xi_n}^{\xi_{n+1}}
\left\|
\boldsymbol{\delta}_n(u)
\right\|_2^2
\,du.
\label{app_frequency}
\end{equation}
By the energy-preserving property of the FrFT,
\begin{equation}
\sum_{p=1}^{P}
\int_{-\infty}^{\infty}
\left|
\widetilde{s}_p(t)-s_p(t)
\right|^2
\,dt
=
\left\|
\widetilde{\mathbf S}_{\alpha}
-
\mathbf S_{\alpha}
\right\|_{L_2}^2.
\label{app_parseval}
\end{equation}
Combining \eqref{app_frequency} and \eqref{app_parseval}, and taking the square root on both sides, yields
\eqref{global_stability_bound}.
\end{proof}


\begin{thebibliography}{00}




\bibitem[Namias(1980)]{Namias1980FrFT}
Namias, V. (1980). The fractional order Fourier transform and its application to quantum mechanics. \emph{IMA Journal of Applied Mathematics}, 25(3), 241--265.

\bibitem[Almeida(1994)]{Almeida1994FrFT}
Almeida, L.~B. (1994). The fractional Fourier transform and time--frequency representations. \emph{IEEE Transactions on Signal Processing}, 42(11), 3084--3091.

\bibitem[Ozaktas et~al.(1996)]{Ozaktas1996DigitalFrFT}
Ozaktas, H.~M., Arikan, O., Kutay, M.~A., \& Bozda\u{g}{\i}, G. (1996). Digital computation of the fractional Fourier transform. \emph{IEEE Transactions on Signal Processing}, 44(9), 2141--2150.

\bibitem[Sejdic et~al.(2009)]{Sejdic2011FrFTSurvey}
Sejdi\'c, E., Djurovi\'c, I., \& Jiang, J. (2009). Time--frequency feature representation using energy concentration: An overview of recent advances. \emph{Digital Signal Processing}, 19(1), 153--183.

\bibitem[Sharma and Joshi(2005)]{Sharma2005PeriodicFrFT}
Sharma, K.~K., \& Joshi, S.~D. (2005). Fractional Fourier transform of bandlimited periodic signals and its sampling theorems. \emph{Optics Communications}, 256(4--6), 272--278.

\bibitem[Tao et~al.(2008)]{Tao2008FrFTSampling}
Tao, R., Deng, B., Zhang, W.-Q., \& Wang, Y. (2008). Sampling and sampling rate conversion of band limited signals in the fractional Fourier transform domain. \emph{IEEE Transactions on Signal Processing}, 56(1), 158--171.

\bibitem[Wei et~al.(2010)]{Wei2010GSEFrFT}
Wei, D., Ran, Q., \& Li, Y. (2010). Generalized sampling expansion for bandlimited signals associated with the fractional Fourier transform. \emph{IEEE Signal Processing Letters}, 17(6), 595--598.

\bibitem[Bhandari and Zayed(2012)]{Bhandari2012ShiftInvariantFrFT}
Bhandari, A., \& Zayed, A.~I. (2012). Shift-invariant and sampling spaces associated with the fractional Fourier transform domain. \emph{IEEE Transactions on Signal Processing}, 60(4), 1627--1637.

\bibitem[Shi et~al.(2014)]{Shi2014SamplingFrFT}
Shi, J., Xiang, W., Liu, X., \& Zhang, N. (2014). A sampling theorem for the fractional Fourier transform without band-limiting constraints. \emph{Signal Processing}, 98, 158--165.

\bibitem[Wei and Li(2016)]{Wei2016GSEMultiFrFT}
Wei, D., \& Li, Y.~M. (2016). Generalized sampling expansions with multiple sampling rates for lowpass and bandpass signals in the fractional Fourier transform domain. \emph{IEEE Transactions on Signal Processing}, 64(18), 4861--4874.

\bibitem[Zhang et~al.(2017)]{Zhang2017FrFTSurvey}
Zhang, Y., Wang, S., Yang, J.-F., Zhang, Z., Phillips, P., Sun, P., \& Yan, J. (2017). A comprehensive survey on fractional Fourier transform. \emph{Fundamenta Informaticae}, 151(1--4), 1--48.

\bibitem[Wang et~al.(2018a)]{Wang2018PeriodicLCT}
Wang, J., Ren, S., Chen, Z., \& Wang, W. (2018a). Periodically nonuniform sampling and reconstruction of signals in function spaces associated with linear canonical transform. \emph{IEEE Communications Letters}, 22(4), 756--759.

\bibitem[Xu et~al.(2018)]{Xu2018OLCTNonuniform}
Xu, S., Huang, L., Chai, Y., \& He, Y. (2018). Nonuniform sampling theorems for bandlimited signals in the offset linear canonical transform. \emph{Circuits, Systems, and Signal Processing}, 37(8), 3227--3244.

\bibitem[Huo and Sun(2020)]{Huo2020RandomLCT}
Huo, H., \& Sun, W. (2020). Nonuniform sampling for random signals bandlimited in the linear canonical transform domain. \emph{Multidimensional Systems and Signal Processing}, 31(3), 927--950.

\bibitem[Zhao et~al.(2018)]{Zhao2018GeneralizedSamplingFrFT}
Zhao, H., Qiao, L., Fu, N., \& Huang, G. (2018).
A generalized sampling model in shift-invariant spaces associated with fractional Fourier transform.
\emph{Signal Processing}, 145, 1--11.

\bibitem[Candan et~al.(2000)]{Candan2000DFRFT}
Candan, C., Kutay, M.~A., \& Ozaktas, H.~M. (2000). The discrete fractional Fourier transform. \emph{IEEE Transactions on Signal Processing}, 48(5), 1329--1337.

\bibitem[Liu et~al.(2014)]{Zhang2014IrregularFrFT}
Liu, X., Shi, J., Xiang, W., Zhang, Q., \& Zhang, N. (2014). Sampling expansion for irregularly sampled signals in fractional Fourier transform domain. \emph{Digital Signal Processing}, 34, 74--81.

\bibitem[Liu et~al.(2015)]{Liu2015FrFTFunctionSpace}
Liu, X., Shi, J., Sha, X., \& Zhang, N. (2015). A general framework for sampling and reconstruction in function spaces associated with the fractional Fourier transform. \emph{Signal Processing}, 107, 319--326.

\bibitem[Xu et~al.(2016)]{Xu2016RandomizedFrFT}
Xu, L., Zhang, F., \& Tao, R. (2016). Randomized nonuniform sampling and reconstruction in fractional Fourier domain. \emph{Signal Processing}, 120, 311--322.

\bibitem[Wang et~al.(2018b)]{Wang2018FracWavelet}
Wang, J., Wang, Y., Ren, S., \& Wang, W. (2018b). Periodically nonuniform sampling and averaging of signals in multiresolution subspaces associated with fractional wavelet transform. \emph{Digital Signal Processing}, 80, 1--11.

\bibitem[Venkataramani and Bresler(2000)]{Venkataramani2000MultibandError}
Venkataramani, R., \& Bresler, Y. (2000). Perfect reconstruction formulas and bounds on aliasing error in sub-Nyquist nonuniform sampling of multiband signals. \emph{IEEE Transactions on Information Theory}, 46(6), 2173--2183.

\bibitem[Ma et~al.(2022)]{Ma2022SpectrumMultiband}
Ma, J., Tao, R., \& Li, Y. (2022). Spectrum analysis for multiband signals with nonuniform sub-Nyquist sampling in the fractional Fourier domain. \emph{IEEE Transactions on Signal Processing}, 70, 3632--3646.

\bibitem[Ma et~al.(2024)]{Ma2024SpectrumNonuniform}
Ma, J., Yang, Y., Tao, R., Li, G., \& Gao, C. (2024). Spectrum analysis for nonuniform sampling of bandlimited and multiband signals in the fractional Fourier domain. \emph{Signal Processing}, 222, 109539.

\bibitem[Ma et~al.(2023)]{Ma2023MIMONonuniform}
Ma, J., Li, G., Tao, R., \& Li, Y. (2023). Nonuniform MIMO sampling and reconstruction of multiband signals in the fractional Fourier domain. \emph{IEEE Signal Processing Letters}, 30, 653--657.

\bibitem[Ma et~al.(2024)]{Ma2025SIMOMIMOMultirate}
Ma, J., Su, X., Gao, C., \& Tao, R. (2024). SIMO and MIMO multirate samplings of multiband signals in the fractional Fourier domain. \emph{SSRN preprint}, 5069678. doi:10.2139/ssrn.5069678.

\bibitem[Venkataramani and Bresler(2003)]{Venkataramani2003MIMOSampling}
Venkataramani, R., \& Bresler, Y. (2003). Sampling theorems for uniform and periodic nonuniform MIMO sampling of multiband signals. \emph{IEEE Transactions on Signal Processing}, 51(12), 3152--3163.

\bibitem[Mishali and Eldar(2010)]{Mishali2010MWC}
Mishali, M., \& Eldar, Y. C. (2010). From theory to practice: Sub-Nyquist sampling of sparse wideband analog signals. \emph{IEEE Journal of Selected Topics in Signal Processing}, 4(2), 375--391.

\bibitem[Li and Stoica(2007)]{Stoica2007MIMORadar}
Li, J., \& Stoica, P. (2007). MIMO radar with colocated antennas. \emph{IEEE Signal Processing Magazine}, 24(5), 106--114.

\bibitem[Shi et~al.(2010)]{Shi2010MultichannelFrFT}
Shi, J., Chi, Y., \& Zhang, N. (2010). Multichannel sampling and reconstruction of bandlimited signals in fractional Fourier domain. \emph{IEEE Signal Processing Letters}, 17(11), 909--912.

\bibitem[Seidner and Feder(2000)]{Seidner2000VSE}
Seidner, D., \& Feder, M. (2000). Vector sampling expansion. \emph{IEEE Transactions on Signal Processing}, 48(5), 1401--1416.

\bibitem[Papoulis(1977)]{Papoulis1977GSE}
Papoulis, A. (1977). Generalized sampling expansion. \emph{IEEE Transactions on Circuits and Systems}, 24(11), 652--654.

\bibitem[Ochiai(2024)]{Ochiai2024PeakPower}
Ochiai, H. (2024). Peak power properties of band-limited signals: With pulse shaping or windowing. \emph{IEEE Transactions on Vehicular Technology}, 73(10), 15200--15213.

\bibitem[3GPP(2025)]{3GPP38753}
3GPP. (2025). Study on spatial channel model for demodulation performance requirements for NR (3GPP TR 38.753, Version 19.0.0, Release 19). \emph{3GPP Technical Report}.



\end{thebibliography}
\end{document}